\documentclass[journal]{IEEEtran}%
\usepackage{amsmath,amssymb,amsthm,bm}
\usepackage{mathtools}
\usepackage{cancel}
\usepackage{cite}
\usepackage{pgfplots}
\usepackage{amsmath}
\usepackage{amsfonts}
\usepackage{amssymb}
\usepackage{graphicx}
\usepackage{balance}
\usepackage{placeins}%
\providecommand{\U}[1]{\protect\rule{.1in}{.1in}}
\pgfplotsset{table/search path={tikz}}

\usepgfplotslibrary{fillbetween}
\pgfplotsset{compat=1.17}

\pgfplotsset{
  fso/.style={
    label style={font=\small},
    tick label style={font=\scriptsize},
    title style={font=\small},
    legend style={font=\scriptsize,draw=black!25,line width=0.3pt,
                  rounded corners=2pt,fill=white,fill opacity=0.85,
                  text opacity=1,inner sep=2pt},
    grid=both,
    grid style={line width=.2pt,draw=gray!25},
  },
  fso plain legend/.style={legend style={draw=none,fill=none}},
  fso N1/.style ={thick,black},
  fso N5/.style ={thick,blue,dashed},
  fso N10/.style={thick,black!40!green,dashdotted},
  fso N20/.style={thick,red,densely dotted},
  fso sim/.style={only marks,mark=o,mark size=1.5pt},
  fso opt/.style={only marks,mark=*,mark size=1.6pt},
  fso band/.style={blue!10},
  fso ref/.style={thin,black,densely dotted},
  lgd/.style={legend style={font=\scriptsize,draw=black!25,line width=0.3pt,
              rounded corners=2pt,fill=white,fill opacity=0.85,
              text opacity=1,inner sep=2pt}},
  lgdplain/.style={legend style={font=\scriptsize,draw=none,fill=none}},
}

\newcommand{\Gbar}{\mathcal{G}}

\DeclareMathOperator{\mmse}{mmse}
\DeclareMathOperator{\lmmse}{lmmse}
\newtheorem{theorem}{Theorem}
\newtheorem{lemma}{Lemma}
\newtheorem{corollary}{Corollary}
\newtheorem{remark}{Remark}
\newtheorem{proposition}{Proposition}
\usepackage{array}
\usepackage[dvipsnames]{xcolor}
\usepackage{microtype}
\usepackage[colorlinks=true, citecolor=ForestGreen, linkcolor=OliveGreen]{hyperref}
\AtBeginDocument{%
\setlength{\abovedisplayskip}{5pt}%
\setlength{\belowdisplayskip}{5pt}%
\setlength{\abovedisplayshortskip}{3pt}%
\setlength{\belowdisplayshortskip}{3pt}}
\newif\ifmarkup
\markupfalse
\newcommand{\new}[1]{\ifmarkup\textcolor{blue}{#1}\else#1\fi}
\newenvironment{newpart}{\ifmarkup\color{blue}\fi}{}
\newcommand{\cmark}{\ensuremath{\checkmark}}
\newcommand{\xmark}{\ensuremath{\times}}
\begin{document}
\bstctlcite{IEEEexample:BSTcontrol}%

\title{Ergodic Rate Analysis of Aperture-Diversity APD FSO Links with
Signal-Dependent Noise}
\author{Khairi~A.~Hamdi and Sarra'a~Abid \thanks{The authors are with the Department
of EEE, The University of Manchester, Manchester, UK (e-mails:
k.hamdi@manchester.ac.uk, \mbox{sarraa.abid@postgrad.manchester.ac.uk}).
This work has been submitted to the IEEE for possible publication. Copyright
may be transferred without notice, after which this version may no longer be
accessible.}}
\maketitle

\begin{abstract}
\new{We develop an ergodic-rate framework for aperture-diversity free-space optical
links employing intensity modulation/direct detection and avalanche photodiode
receivers. Under a conditional Gaussian model, signal-dependent shot noise
makes the combined signal-to-noise ratio a quadratic-over-affine function of
the total fading gain, for which neither the gain sum nor this ratio generally
has a closed-form density. A three-root factorisation reduces the ergodic
logarithmic averages to single integrals involving only the moment generating
function of the total gain, without requiring the distribution or transform of
the signal-to-noise ratio. The framework applies to non-identical and
correlated apertures and general fading models with known transforms. For
signal-independent noise, it gives the fading average of the entropy-power
achievable rate exactly. For avalanche noise, the logarithmic expression
serves as a reference envelope, and we establish two-sided mutual-information
bounds at every fading and signal level, also under a peak constraint, with an
additional lower bound tighter at high signal levels. At low signal levels, the envelope follows the second moment or the mean of the fading gain, depending on the dominant noise; at high signal levels, shot noise halves the weight of the mean logarithm of the gain. We also bound
maximal-ratio combining and extend the framework to visible light links with
angle-diversity reception and random LED activity. Our numerical results show
that a fixed avalanche gain nearly matches per-fade gain adaptation in the
ergodic envelope, except in extreme turbulence, and that, with avalanche gain,
small detectors at higher bandwidth can outperform one detector of equal area.}
\end{abstract}

\begin{IEEEkeywords}
Avalanche photodiodes, diversity reception, free-space
optical communication, signal-dependent noise.
\end{IEEEkeywords}

\section{Introduction}

\label{sec:intro}
\begin{newpart}
Free-space optical (FSO) links mostly use intensity modulation and direct
detection (IM/DD), and turbulence makes the received irradiance
random~\cite{Andrews,khalighi2014survey}. With several receive apertures a deep fade at
one aperture can be offset at another. Apertures spaced by more than the
correlation length fade almost independently, while closely spaced ones share
the large-scale part of the irradiance~\cite{Anguita2007}. In visible light communication (VLC), an angle-diversity receiver has several photodiodes on one device, each facing a different direction~\cite{AlSakkaf2024adr}. Their gains depend on each other through their shared position, and are random when the user moves or the set of active LEDs changes. 

Ergodic analyses of FSO links mostly assume noise of fixed variance. With one aperture, Ansari \emph{et al.}~\cite{AnsariAlouiniCheng2015} approximate the ergodic capacity at high and low SNR with nonzero-boresight pointing errors. The IM/DD lower bound $\mathbb{E}[\log_{2}(1+\frac{e}{2\pi}\gamma)]$ is averaged under M\'{a}laga turbulence in~\cite{Ansari2016} and for a UAV-assisted RF/FSO relay in~\cite{Qu2022uav}, and Xu \emph{et al.}~\cite{Xu2023uav} give the outage probability and BER of UAV-assisted FSO relays. With several apertures the density of the sum is not simple. Zhang \emph{et al.}~\cite{zhang2015mimo}
approximate it for EGC and evaluate the ergodic capacity, noting that the
approximation is poor for unbalanced branches. Miridakis and
Tsiftsis~\cite{miridakis2017egc} use mixture-gamma branches for the outage and
error rate of EGC with pointing errors. Miao and Li~\cite{MiaoLi2022} approximate sums of
log-normal--Rician channels, with accuracy that
falls as the number of apertures grows, and Shakir \emph{et al.}~\cite{Shakir2024} approximate sums of gamma--gamma channels with pointing errors and evaluate the ergodic capacity. Zhu \emph{et al.}~\cite{Zhu2018corr} give the asymptotic outage probability for equicorrelated log-normal branches. Pham \emph{et al.}~\cite{Pham2018} give the average achievable rate of EGC and MRC over correlated gamma--gamma branches, using an approximation of the correlated sum. Earlier MGF methods~\cite{Hamdi2008,DiRenzo2010} need the MGF of the SNR; for MRC it is a product of the branch MGFs, but for EGC it is not. Using Mittag-Leffler and Fox $H$-functions, Yilmaz and Alouini~\cite{YilmazAlouini2012} write the capacity of EGC and MRC, for non-identical and correlated branches, as one integral of the derivative of the joint MGF of a sum of powers of the branch amplitudes; their method needs an SNR that is a power of the combined gain. In all these works the noise variance is fixed, so the SNR is the received signal power divided by a constant. In an APD receiver the shot-noise variance grows with the received power, so these methods do not apply directly.

A second line of work studies the capacity of the intensity channel itself. For
noise independent of the signal, Lapidoth, Moser and Wigger~\cite{LMW2009} bound the capacity under nonnegativity,
peak and average constraints, and Chaaban \emph{et al.}~\cite{Chaaban2022}
survey these results; Al-Sallami \emph{et al.}~\cite{AlSallami2024} average
such bounds over the measured fading of a vehicle-to-vehicle VLC link. When the
noise depends on the input, Moser~\cite{Moser2012} derives lower and
asymptotic upper bounds for a channel without fading, with high-power pre-log
$\frac12$; Ghourchian \emph{et al.}~\cite{Ghourchian2018} give a sufficient
condition for $h(Y)\ge h(X)$ for a general class of signal-dependent channels;
Wang \emph{et al.}~\cite{Wang2021} bound peak- and average-limited VLC
capacity with signal-dependent noise, and~\cite{Wang2023secrecy} the secrecy
capacity. ElMoslimany and Duman~\cite{ElMoslimany2018} show that, with an amplitude limit, the capacity-achieving input is discrete, also under fading. Apart from~\cite{AlSallami2024,ElMoslimany2018}, these works treat a fixed channel,
and none has receive diversity.

In avalanche-photodiode (APD) receivers, fading and signal-dependent noise appear together.
Personick~\cite{Personick1971} gives the avalanche statistics, and Gagliardi and Karp~\cite{GagliardiKarp} the Gaussian APD model with an excess-noise factor that we adopt. Kiasaleh~\cite{Kiasaleh2005} gives the PPM error rate of an APD
receiver in turbulence, and Khan and Cowley~\cite{KhanCowley2011} the error rate and on--off keying capacity of one link with signal-dependent noise and no fading. Cvijetic \emph{et al.} bound the PPM error rate of an APD
array~\cite{cvijetic2008bounds}, where the shot noise depends on the fade.
Luong \emph{et al.}~\cite{Luong2013} evaluate the BPSK error rate of one APD
receiver and report the binary-channel capacity at the average error rate.
Gu \emph{et al.}~\cite{Gu2020apd} and Chang \emph{et al.}~\cite{Chang2022apd} find that the optimal APD gain depends on the temperature; in~\cite{Gu2020apd} it does not depend on the signal strength, and in~\cite{Chang2022apd} it depends only weakly on the turbulence. The accuracy of the Gaussian APD model depends on the gain and the channel~\cite{Guo2025apd}. APD receivers for FSO are still an active experimental topic~\cite{Giggenbach2022,Ferraro2025}.

\begin{table*}[t]
\caption{Comparison with related work (\cmark: yes; \xmark: no; --: not applicable).}%
\label{tab:litcompare}%
\centering
\ifmarkup\color{blue}\fi
{\footnotesize
\renewcommand{\arraystretch}{1.1}\setlength{\tabcolsep}{3.5pt}
\begin{tabular}{l*{14}{c}}
\hline
Work & \cite{AnsariAlouiniCheng2015} & \cite{Ansari2016,Qu2022uav} & \cite{Xu2023uav} & \cite{zhang2015mimo} & \cite{miridakis2017egc} & \cite{MiaoLi2022,Shakir2024} & \cite{Zhu2018corr} & \cite{Pham2018} & \cite{YilmazAlouini2012}$^{b}$ & \cite{cvijetic2008bounds} & \cite{Luong2013,Gu2020apd,Chang2022apd}$^{c}$ & \cite{Moser2012,Ghourchian2018,Wang2021} & \cite{AlSallami2024} & This work\\\hline
Aperture diversity & \xmark & \xmark & \xmark & \cmark & \cmark & \cmark & \cmark & \cmark & \cmark & \cmark & \xmark & \xmark & \xmark & \cmark\\
Non-identical branches & -- & -- & -- & \cmark & \cmark & \xmark & \xmark & \xmark & \cmark & \xmark & -- & -- & -- & \cmark\\
Correlated branches & -- & -- & -- & \xmark & \xmark & \xmark & \cmark & \cmark & \cmark & \xmark & -- & -- & -- & \cmark\\
Signal-dependent noise & \xmark & \xmark & \xmark & \xmark & \xmark & \xmark & \xmark & \xmark & \xmark & \cmark & \cmark & \cmark & \xmark & \cmark\\
Ergodic rate & \cmark & \cmark & \xmark & \cmark & \xmark & \cmark & \xmark & \cmark & \cmark & \xmark & \xmark & \xmark & \cmark & \cmark\\
Exact fading average & \xmark$^{d}$ & \cmark & -- & \xmark & -- & \xmark & -- & \xmark & \cmark & -- & -- & -- & \cmark & \cmark\\
Proven rate bound & \cmark$^{a}$ & \cmark$^{a}$ & \xmark & \xmark & \xmark & \xmark & \xmark & \xmark & -- & \xmark & \xmark & \cmark & \cmark & \cmark\\\\[-9pt]\hline
\end{tabular}

\smallskip
\parbox{0.95\textwidth}{\raggedright
$^{a}$Lower bound of~\cite{LMW2009} for noise independent of the signal.
$^{b}$Coherent RF combining, where $\log(1+\gamma)$ is the capacity; correlation is in the general theorem only.
$^{c}$\cite{Luong2013} gives the binary-channel capacity at the average error rate.
$^{d}$Exact for zero boresight only. The single-link work~\cite{KhanCowley2011}, with signal-dependent noise and the on--off keying capacity without fading, is discussed in the text.}
}\end{table*}

Table~\ref{tab:litcompare} shows three points. First, the diversity works assume noise that does not depend on the signal, except~\cite{cvijetic2008bounds}, which gives error-rate bounds; their ergodic rates are approximate~\cite{zhang2015mimo,MiaoLi2022,Shakir2024,Pham2018} or need an SNR that is a power of the gain~\cite{YilmazAlouini2012}. Second, the APD works~\cite{Luong2013,Gu2020apd,Chang2022apd} use one aperture and report error rates. Third, the proven bounds under signal-dependent noise~\cite{Moser2012,Ghourchian2018,Wang2021} are for a fixed channel. To our
knowledge, no work evaluates exactly the fading average of rate bounds for an
APD link with aperture diversity and signal-dependent noise. The difficulty comes from the form of the SNR. Given the combined irradiance $H$, the signal power grows as $H^{2}$, the shot-noise variance grows as $H$, and background and thermal noise add a fixed floor. So the SNR is
\begin{equation}
\gamma(H)=\frac{aH^{2}}{bH+Nc}, \label{eq:intro_rational_snr}%
\end{equation}
with $a$ the signal scale, $b$ the shot-noise scale, $c$ the floor of one
aperture and $N$ the number of apertures. This SNR is neither linear nor quadratic in $H$. Its envelope $\frac12\ln(1+\gamma(H))$ is not the mutual information of the intensity channel, and the average of the envelope over the fading still needs the distribution of $H$. The core of our method is a three-root factorisation of $1+\gamma(H)$, which turns every logarithmic average into one
integral of $\mathcal{M}_{H}(z)=\mathbb{E}[e^{-zH}]$. The contributions are:
\begin{itemize}
\item \emph{Exact ergodic averages without the distribution of the sum} (Lemma~\ref{lem:mgf}), our main contribution. They hold for the rational SNR \eqref{eq:intro_rational_snr}, for any fading law with a known MGF, for non-identical apertures, and for correlated apertures with a shared component or, for gamma--gamma fading, with correlation that decays with distance. For noise independent of the signal, Lemma~\ref{lem:noiselim} gives the average with the MGF itself, not its derivative as in~\cite{YilmazAlouini2012}.
\item \emph{Per-fade bounds in SNR form.} The per-fade results build on known
bounds for intensity channels~\cite{LMW2009} and for signal-dependent
noise~\cite{Moser2012,Ghourchian2018}; we write them in terms of $\gamma(H)$
(Theorem~\ref{thm:sandwich}, Proposition~\ref{prop:idea1}), for a general
input, with the exponential and the peak-constrained inputs as corollaries.
\item \emph{Limits and receiver design}: four limiting regimes
(Proposition~\ref{prop:corners}), the high-SNR slope of the ergodic mutual
information, numerical evidence, explained by the limits, that, except in extreme turbulence, the classical SNR-optimal APD gain at the mean channel nearly maximises the ergodic envelope, and a bracket for MRC
(Proposition~\ref{prop:mrc}).
\item \emph{Applications}: one large detector against an array, and a VLC link
with an angle-diversity receiver and random LED activity, where the method
needs only the joint PGF of the activity (Section~\ref{sec:peakres}).
\end{itemize}
Our bounds are for given input distributions, not for the capacity, which~\cite{Moser2012,Wang2021} bound over all inputs; our work brings fading and aperture diversity to the analysis of signal-dependent noise. Sections~\ref{sec:model}
to~\ref{sec:design} give the channel, the per-fade bounds, the gain-MGF
representation with correlated apertures and MRC, the limits, and the
numerical results.
\end{newpart}

\section{System Model and Assumptions}

\label{sec:model} We consider a single-transmitter free-space optical (FSO)
link received by $N$ apertures. Each aperture has an identical
avalanche-photodiode (APD) front end with a given responsivity, average
avalanche gain $M$, and McIntyre excess-noise factor $F=k_{A}M+(1-k_{A}%
)(2-1/M)$~\cite{McIntyre1966}, where $k_{A}$ is the ionisation ratio. At $M=1$
there is no multiplication, $F=1$, and the detector reduces to a PIN
photodiode. We combine the $N$ electrical outputs with equal weights
(Section~\ref{sec:combining}). Throughout, reception is
intensity-modulation/direct-detection (IM/DD) with receiver channel-state
information (CSI) on the fades but not on the instantaneous noise levels.

\subsection{The signal-dependent Gaussian channel}

\label{sec:sdg-model} We adopt the \emph{signal-dependent Gaussian}
(input-dependent-noise) channel throughout: conditioned on the fades, a single
branch is
\begin{equation}
Y=S+W,\qquad W\mid X\sim\mathcal{N}\!\bigl(0,\;\beta_{1} S+\beta_{0}\bigr),
\label{eq:sdg}%
\end{equation}
where $S=S(X,h)$ is the detected signal. It is a deterministic function of the
transmitted intensity $X$ and the fade $h$, linear in each, so $S$ is random
through $X$ with $\mathbb{E}[S\mid h]\propto h$. The noise variance $\beta_{1}
S$ is the signal-proportional shot term, and $\beta_{0}$ is the fixed
background-plus-thermal floor. This is the input-dependent Gaussian channel of Moser~\cite{Moser2012}, written with the APD parameters. The same model is used in capacity studies of optical and visible light channels~\cite{Wang2021,Wang2023secrecy,Chaaban2022}, and signal-dependent noise also limits high-rate IM/DD fibre links~\cite{Villenas2025}.

The affine (signal-dependent) noise variance in \eqref{eq:sdg} is a direct
consequence of APD shot-noise physics. The shot variance is proportional to
the mean detected photocurrent, and the excess-noise factor $F$ amplifies it,
while background and thermal noise contribute a fixed floor. To make this
explicit at the level of the post-detection SNR, write $K_{s}=\bar{n}h$ for
the average signal count per channel use ($\bar{n}$ is the mean received
signal photon count). Write $K_{b}$ for the background count and
$\sigma_{\mathrm{th}}^{2}$ for the thermal-noise power. The direct-detection
SNR is then
\begin{equation}
\gamma(h)=\frac{K_{s}^{2}}{F(K_{s}+K_{b})+\sigma_{\mathrm{th}}^{2}/M^{2}%
}=\frac{(\bar{n}h)^{2}}{F\bar{n}\,h+FK_{b}+\sigma_{\mathrm{th}}^{2}/M^{2}},
\label{eq:sinr}%
\end{equation}
holding under the adopted count-domain normalisation and matched-filter
receiver model~\cite[\S 4.3]{GagliardiKarp},~\cite[\S 11.4.1]{Andrews}.
Equation~\eqref{eq:sinr} is the SNR of the best \emph{linear} (LMMSE) receiver for
\eqref{eq:sdg}. Write $r\triangleq\mathrm{Cov}(S,Y)/\sqrt{\mathrm{Var}%
(S)\,\mathrm{Var}(Y)}$ for the correlation coefficient. Using $\mathbb{E}%
[W\mid X]=0$, which gives $\mathrm{Cov}(S,Y)=\mathrm{Var}(S)$ and
$\mathrm{Var}(Y)=\mathrm{Var}(S)+\mathrm{Var}(W)$, one has
\begin{equation}
\gamma(h)\;=\;\frac{r^{2}}{1-r^{2}}\;=\;\frac{\mathrm{Var}(S)}{\mathrm{Var}%
(W)} \label{eq:rho}%
\end{equation}
for \emph{any} finite-variance input -- no Gaussianity assumed. Identifying
the right-hand side with \eqref{eq:sinr} uses the adopted input normalisation
$\mathbb{E}[X]=\mathrm{Var}(X)=1$, under which $\mathrm{Var}(S\mid
h)=K_{s}^{2}$ and $\mathbb{E}[\mathrm{Var}(W\mid X)]=F(K_{s}+K_{b}%
)+\sigma_{\mathrm{th}}^{2}/M^{2}$. For a general input, the LMMSE SNR is
$\mathrm{Var}(S)/\mathrm{Var}(W)$ with those two moments recomputed\new{; for
unit mean and variance $v$ it is $v\gamma(h)$, and $\gamma(h)$ always denotes
the value at $v=1$}. Writing
$a=\bar{n}^{2}$, $b=F\bar{n}$, and $c=FK_{b}+\sigma_{\mathrm{th}}^{2}/M^{2}$
for the three constants of \eqref{eq:sinr}, the SNR takes the compact rational
form
\begin{equation}
\gamma(h)=\frac{ah^{2}}{bh+c}. \label{eq:sinr_abc}%
\end{equation}

The count-domain normalisation absorbs responsivity, electron charge,
bandwidth, and integration time, so all quantities in \eqref{eq:sinr_abc} are
dimensionless and $K_{b}$ and $\sigma_{\mathrm{th}}^{2}/M^{2}$ are both in squared counts and can be added. The factor $M^{2}$ referring thermal noise to the pre-multiplication input is the standard APD convention~\cite{Personick1971,GagliardiKarp}.

\new{The Gaussian form of \eqref{eq:sdg} is an approximation. The APD output
is a compound Poisson count, in which each signal or background
photo-electron is multiplied by a random avalanche gain, and the thermal noise
of the amplifier is Gaussian and independent of the signal. For most mean counts
used here, the compound Poisson count is close to a Gaussian variable with the same mean and variance~\cite{GagliardiKarp}. By
\eqref{eq:sinr}, signal shot noise dominates when $F\bar nh$ exceeds the floor
$FK_{b}+\sigma_{\mathrm{th}}^{2}/M^{2}$. With a PIN detector ($M=1$) the
thermal term usually dominates; avalanche gain divides it by $M^{2}$, at the
cost of the excess-noise factor $F$. The analysis keeps both terms, and
Section~\ref{sec:fourcorners} gives the limits in which either one
dominates.}

\new{This quadratic-over-affine SNR, rational in $h$, is the classical APD
form~\cite{Personick1971,Kiasaleh2005}.}

\subsection{Aperture diversity and equal-gain combining}

\label{sec:combining} Each aperture $i$ has a turbulence fade $h_{i}\ge0$ (normalised, $\mathbb{E}[h_{i}]=1$), \new{independent across apertures unless stated otherwise (Sections~\ref{sec:corr} and~\ref{sec:corrres})}; the apertures may be
statistically \emph{non-identical}, experiencing different turbulence
regimes~\new{\cite{zhang2015mimo,miridakis2017egc}}. The receiver sums the $N$ detected
photocurrents with equal weights; we refer to this as equal-gain combining
(EGC), though in this IM/DD setting it is equal-weight summation of
nonnegative photocurrents rather than phase-aligned electrical combining.
Setting the combining weights requires \emph{no} CSI -- neither the fading
gains nor the per-branch noise levels -- while we use the receiver CSI assumed
above only to condition the mutual information on the fade. We take the branch
noises to be conditionally independent given $(X,\{h_{i}\})$, so their
variances add. \new{This holds when each aperture has its own APD and
transimpedance amplifier (TIA) and the outputs are added after the TIAs, so
each branch adds its own thermal noise. If the photocurrents were added at the
input of one TIA, the thermal noise would enter once, and the results below
hold with the floor $Nc$ replaced by $NFK_{b}+\sigma_{\mathrm{th}}^{2}/M^{2}$.} The signals add as $\bar n H$, where
\begin{equation}
H=\sum_{i=1}^{N}h_{i}. \label{eq:Hsum}%
\end{equation}
The signal-proportional shot noise adds in the same way, and each detector
contributes its own fixed background-plus-thermal floor; these floor terms add
across the $N$ branches. This gives the combined channel
\begin{equation}
Y=S+W,\qquad W\mid X\sim\mathcal{N}\!\bigl(0,\;bH X+Nc\bigr), \label{eq:sdg3}%
\end{equation}
the same as \eqref{eq:sdg} with $h$ replaced by $H$, with $\mathrm{Var}%
(S)=aH^{2}$ and $\mathrm{Var}(W)=bH+Nc$ for the unit-mean, unit-variance
exponential input of Section~\ref{sec:epi}. Hence
\begin{equation}
\gamma(H)=\frac{aH^{2}}{bH+Nc}, \label{eq:geff3}%
\end{equation}
exactly \eqref{eq:sinr_abc} with $h$ replaced by $H$. \new{All quantities in
\eqref{eq:sdg3} are real scalars: the branch gains form the vector
$\mathbf{h}=[h_{1},\ldots,h_{N}]^{T}\in\mathbb{R}_{+}^{N}$, but the channel
depends on it only through $H$. With CSI on each branch, maximal-ratio
combining (MRC) is also possible; Section~\ref{sec:mrc} bounds its envelope
from both sides by EGC-type expressions. We study EGC because it needs no CSI at the combiner. Separate apertures
have one more advantage: when spaced beyond the correlation length, their fading becomes effectively uncorrelated~\cite{Khalighi2009}.}

\section{Per-Fade Mutual Information}

\label{sec:rates} This section bounds the per-fade mutual information
\begin{equation}
I(H)\triangleq I(X;Y\mid H)\new{=h(Y\mid H)-h(Y\mid X,H)} \label{eq:IH}%
\end{equation}
of the combined channel, using the
signal-dependent Gaussian channel \eqref{eq:sdg} and the intensity input
\new{of} Section~\ref{sec:epi}. We start with the case in
which the noise does not depend on the signal, where an exact achievable rate
is available. We then turn to the avalanche receiver, where it is not, and
derive \new{two-sided} bounds instead. We write all bounds in terms of the same
rational SNR \eqref{eq:geff3}, and they hold at \emph{every} SNR, so that they
transfer to the ergodic average of Section~\ref{sec:analysis}. Capacity bounds under a peak constraint are available~\cite{Wang2021,Wang2023secrecy}; we need bounds for a given input in terms of $\gamma(H)$.

\subsection{Signal-independent noise}

\label{sec:epi} Throughout, ``evaluated exactly'' means that an expectation is
computed without approximation; it does not assert that a bound coincides with
$I(H)$. Following common practice for the Gaussian intensity channel, we take
the transmitted optical intensity $X$ to be the unit-mean exponential
($\mathbb{E}[X]=\mathrm{Var}(X)=1$). This is the maximum-entropy law on the
nonnegative half-line under an average-intensity constraint, and the standard
achievability input for that channel~\cite{LMW2009,Chaaban2022}.
We adopt it as a tractable, physically meaningful benchmark, not as a
capacity-achieving input for the APD channel. \new{Theorem~\ref{thm:sandwich}
and Proposition~\ref{prop:idea1} below hold for any input with unit mean and
variance $v$, and Corollary~\ref{cor:peak} covers a peak-constrained input.}

\begin{lemma}
[Signal-independent noise]\label{lem:epi} Let \new{the input be the unit-mean
exponential and} the conditional noise variance
be independent of $X$. Then the entropy-power inequality gives the achievable
rate $\mathcal{R}(H)\le I(H)$~\cite{LMW2009}, where
\begin{equation}
\mathcal{R}(H)=\tfrac12\ln\bigl(1+\tfrac{e}{2\pi}\gamma(H)\bigr). \label{eq:Rdef}%
\end{equation}
This covers the noise-limited case $b=0$. The gap between $\mathcal{R}(H)$ and capacity
vanishes as the intensity grows~\cite{LMW2009}, so Section~\ref{sec:noiselim}\new{, with $a$ replaced by $ae/(2\pi)$,} evaluates the asymptotic ergodic capacity, not merely an achievable rate.
\end{lemma}

\subsection{Signal-dependent noise: the two penalties}

\label{sec:penalties} For $b>0$ the noise depends on the input, and the entropy-power route of Lemma~\ref{lem:epi} is closed.
We therefore bound $I(H)$ on both sides\new{, for an intensity input $X\ge0$
with $\mathbb{E}[X]=1$ and $\mathrm{Var}(X)=v$}. Both bounds use what we call the \emph{envelope}
\begin{equation}
\new{\mathcal{G}_{X}(h)\triangleq\tfrac{1}{2}\ln\bigl(1+v\gamma(h)\bigr)},
\label{eq:envelope}%
\end{equation}
the AWGN capacity expression evaluated at the LMMSE SNR \new{$v\gamma(h)$ of}
\eqref{eq:rho}~\cite{CoverThomas}. This is a reference quantity, not an
operational rate: a Gaussian codebook violates the nonnegativity intrinsic to
intensity modulation, so \new{$\mathcal{G}_{X}$} is not \new{in general an achievable rate} here.
Theorem~\ref{thm:sandwich} below brackets it two-sidedly with proven
offsets. Two penalty terms measure the cost: $D_{X}$, how far the input is from Gaussian, and $J_{X}$, how far the noise is from signal-independent. The lower penalty
\begin{equation}
\new{D_{X}}\;=\;\mathrm{D}_{\mathrm{KL}}\!\left(  p_{X}\,\Vert\,\phi\right)
\;=\;\new{\tfrac{1}{2}\ln(2\pi e\,v)-h(X)}
\label{eq:Ddef}%
\end{equation}
is the relative entropy of the input to its variance-matched Gaussian $\phi$.
It is fade-independent, and by affine invariance it does not depend on the
input mean. The upper penalty
\begin{equation}
\new{J_{X}}(H)\;=\;\tfrac{1}{2}\Bigl[\ln(bH+Nc)-\mathbb{E}\left[  \ln(bHX+Nc)\right]
\Bigr]\;\geq\;0 \label{eq:Jdef}%
\end{equation}
is the Jensen gap of the logarithm of the noise variance; \new{for $v>0$,} it is zero only when $b=0$.

\subsection{The two-sided bound}

\label{sec:bracket}

\begin{theorem}
[Per-fade bounds]\label{thm:sandwich} For the channel \eqref{eq:sdg3} with
\new{any intensity input $X\ge0$ with $\mathbb{E}[X]=1$ and
$v=\mathrm{Var}(X)<\infty$,} and any $b\geq0$, in \emph{nats},
\begin{subequations}
\label{eq:sandwich}%
\begin{align}
I(H)  &  \;\leq\ \;\new{\mathcal{G}_{X}(H)+J_{X}(H)},\label{eq:sandwich_up}\\
I(H)  &  \;\geq\;\ \new{\mathcal{G}_{X}(H)-D_{X}}, \label{eq:sandwich_lo}%
\end{align}
where \new{$\mathcal{G}_{X}$, $D_{X}$ and $J_{X}$ are given by \eqref{eq:envelope},
\eqref{eq:Ddef} and \eqref{eq:Jdef}. The upper edge needs no density; the lower edge needs $X$ to have a density with finite $h(X)$. If
$\mathbb{E}[\ln X]>-\infty$, the \emph{width} of the bracket tends to
$D_{X}-\frac12\mathbb{E}[\ln X]$ in the shot-noise-limited regime.}
\end{subequations}
\end{theorem}

\begin{IEEEproof}
We give a sketch here to identify the principal steps. \emph{Upper edge
\eqref{eq:sandwich_up}:} write $I=h(Y)-h(Y\mid X)$, bound $h(Y)$ by its
max-entropy value, and evaluate the conditionally Gaussian $h(Y\mid X)$. The
$2\pi e$ factors cancel, leaving \new{$\mathcal{G}_{X}(H)+J_{X}(H)$ with
$J_{X}\ge0$} by Jensen's inequality. \emph{Lower edge \eqref{eq:sandwich_lo}:} write
$I=h(S)-h(S\mid Y)$, bound the posterior entropy by its Gaussian value at
fixed variance, and bound the minimum MSE by the linear MSE. With
\eqref{eq:rho} this yields \new{$\mathcal{G}_{X}(H)-D_{X}$}, invoking \emph{no}
independence between $W$ and $X$. Appendix~\ref{app:thm1} provides the
complete proof\new{; it uses the input only through $v$, $h(X)$ and
$\mathbb{E}[\ln(bHX+Nc)]$}.
\end{IEEEproof}

\new{When $b=0$, the entropy-power inequality gives, for any input of
Theorem~\ref{thm:sandwich} with a density,
\begin{equation}
I(H)\ge \mathcal{R}_{X}(H)=\tfrac{1}{2}\ln\bigl(1+v\,e^{-2D_{X}}\gamma(H)\bigr),
\label{eq:epi_gen}%
\end{equation}
which is \eqref{eq:Rdef} for the exponential input.}

\begin{newpart}
\begin{corollary}
[Exponential input]\label{cor:exp} For the unit-mean exponential input,
$v=1$ and $h(X)=1$. We write $\mathcal{G}$, $D$ and $J$ for
$\mathcal{G}_{X}$, $D_{X}$ and $J_{X}$, so that
$\mathcal{G}(h)=\frac12\ln(1+\gamma(h))$, $D=\frac12\ln(2\pi/e)\approx0.4189$~nats,
and $\mathcal{G}(H)-D\le I(H)\le\mathcal{G}(H)+J(H)$, with
\begin{equation}
\new{J(H)=\tfrac12\bigl[\ln(1+u)-e^{1/u}\,\mathrm{E}_{1}(1/u)\bigr],\quad u=bH/(Nc),}
\label{eq:Jclosed}%
\end{equation}
where $\mathrm{E}_{1}$ is the exponential integral~\cite[\S8.21]{GradshteynRyzhik}. As $H$ grows past $Nc/b$
(shot-noise-limited),
$J(H)\to-\frac12\mathbb{E}[\ln X]=\gamma_{\mathrm{E}}/2\approx0.289$~nats,
where $\gamma_{\mathrm{E}}\approx0.5772$ is the Euler constant, and the width
tends to $D+\gamma_{\mathrm{E}}/2\approx0.708$~nats ($\approx1.02$~bits).
\end{corollary}

\begin{corollary}
[Peak and average constraints]\label{cor:peak} Under a peak constraint
$0\le X\le A$ with unit mean \new{and $A\ge2$}, the largest entropy is attained by the
truncated exponential
\begin{equation}
p(x)=e^{-\lambda x}/Z,\quad Z=(1-e^{-\lambda A})/\lambda,\quad0\le x\le A,
\label{eq:truncexp}%
\end{equation}
with $\lambda$ the unique root of $1/t-1/(e^{t}-1)=1/A$,
$t=\lambda A$~\cite{LMW2009},~\cite[Ch.~12]{CoverThomas}\new{; this is \cite[Eqs.~(13), (42)]{LMW2009} with $\mu^{*}=t$ and their average-to-peak ratio $1/A$}. For it,
Theorem~\ref{thm:sandwich} holds with
\begin{equation}
v=\frac{2-e^{-t}(t^{2}+2t+2)}{\lambda^{2}(1-e^{-t})}-1,\quad
D_{X}=\tfrac{1}{2}\ln(2\pi e\,v)-\ln Z-\lambda. \label{eq:vDpeak}%
\end{equation}
Here $A=2$ gives the uniform input ($\lambda=0$, $v=1/3$), and $A\to\infty$ the
exponential input. \new{For $A<2$ the average constraint is inactive, and the uniform input on $[0,A]$ applies~\cite{LMW2009}; its mean is $A/2<1$, so it is not used here.}
\end{corollary}

\begin{remark}
[$M$-PAM]\label{rem:mpam} $M$-PAM with unit mean (\new{$M$} levels
\new{equally spaced from $0$ to $2$}) has peak-to-average ratio $2$ and tends in law to the
uniform input as $M$ grows. The \new{input is bounded} and the noise variance lies
in $[Nc,2bH+Nc]$, so $I(H)$ is continuous in the input law, and the rate of
large-order $M$-PAM tends to the uniform-input rate that
Corollary~\ref{cor:peak} brackets. For every $M$ the upper edge applies
directly.
\end{remark}
\end{newpart}

\subsection{An entropy-based lower bound}

\label{sec:idea1} A second lower bound follows by an independent route. It
uses a general sufficient condition for $h(Y)\ge h(S)$ in signal-dependent
noise channels~\cite{Ghourchian2018}, and it is expressed in the same
\new{$v\gamma(H)$, $D_{X}$, $J_{X}(H)$} terms.

\begin{proposition}
[Entropy-based lower bound]\label{prop:idea1} For the channel \eqref{eq:sdg3}
with \new{any input of Theorem~\ref{thm:sandwich} that has a density} and any $b>0$, in nats,
\begin{equation}
I(H)\ \ge\ \tfrac12\ln\new{(v\gamma(H))}\ -\ \new{D_{X}}\ +\ \new{J_{X}}(H), \label{eq:idea1}%
\end{equation}
\new{which for the exponential input (Corollary~\ref{cor:exp}) is
$\frac12\ln\gamma(H)-D+J(H)$}.
\end{proposition}

\begin{IEEEproof}
Ghourchian \emph{et al.}~\cite{Ghourchian2018} treat channels of the form $%
V=U+\sigma(U)Z$, with input $U$, standard normal $Z$, and a conditional
standard deviation depending on the input. Fix $H$ and take $U=S=\sqrt
a\,HX$ as the input. Our channel \eqref{eq:sdg3} is already of that form,
with
\begin{equation}
\sigma^2(S)=\frac{b}{\sqrt a}\,S+Nc.  \label{eq:sigmaS}
\end{equation}
The two coefficients here are independent of $H$: $S$ alone carries the
$H$-dependence of the
noise variance $bHX+Nc$ in \eqref{eq:sdg3}. We apply the
result separately for each fixed $H$, so we need only the conditional law
of $S$ given $H$ -- \new{the input law scaled by $\sqrt a H$} -- with no need for
uniformity in $H$. By~\cite[Prop.~1]{Ghourchian2018}, $h(V)\ge h(U)$ whenever $\int f_{V\mid
U}(y\mid u)\,\mathrm{d}u\le1$ for all $y$. For the affine variance
\eqref{eq:sigmaS} this is verified directly: substituting $w=\sigma(u)$ and
then $s=(w^{2}-B_{y})/(\kappa w)$, with $\kappa=b/\sqrt a$ and $B_{y}=\kappa
y+Nc$, gives $\int f_{V\mid U}(y\mid u)\,\mathrm du=2\int_{s_{0}}^{\infty}
\varphi(s)q(s)\,\mathrm ds$, where $\varphi$ is the standard normal density,
$w(s)$ is the positive root of $s=(w^2-B_{y})/(\kappa w)$,
$q(s)=w(s)^{2}/(w(s)^{2}+B_{y})$ and
$s_{0}=-y/\sqrt{Nc}$. This needs $B_{y}>0$, that is $y>-Nc/\kappa$; there
$w(s)w(-s)=B_{y}$ gives $q(s)+q(-s)=1$, so the integral over the whole line is
exactly $1$ and the truncation at $s_{0}$ leaves $\int f_{V\mid U}\,\mathrm
du\le1$. For $y\le-Nc/\kappa$ the bound is direct: $u-y\ge
u+Nc/\kappa=\sigma^2(u)/\kappa$ for $u\ge0$, so the exponent is at most
$-\sigma^2(u)/(2\kappa^{2})$ and, with $t=\sigma^2(u)$, $\int_0^\infty
f_{V\mid U}\,\mathrm du\le(\kappa\sqrt{2\pi})^{-1}\int_{Nc}^{\infty}
t^{-1/2}e^{-t/(2\kappa^{2})}\,\mathrm dt<1$, since $\int_0^\infty
t^{-1/2}e^{-t/(2\kappa^2)}\,\mathrm dt=\kappa\sqrt{2\pi}$ and $Nc>0$. The
condition thus holds for every $y\in\mathbb{R}$. Combined with their Lemma~1, this gives $I(H)\ge h(S\mid H)-\mathbb{E}[\ln\sigma(S)\mid H]-h(Z)$.
Substituting $h(S\mid
H)=\new{h(X)}+\ln(\sqrt aH)$, $h(Z)=\tfrac12\ln(2\pi e)$, and
$\mathbb{E}[\ln\sigma^2(S)\mid H]=\mathbb{E}[\ln(bHX+Nc)]$ (the rescaling by $\sqrt a$
cancels between the two terms), and collecting terms \new{with
\eqref{eq:Ddef} and \eqref{eq:Jdef}}, gives \eqref{eq:idea1}.
\end{IEEEproof}

\subsection{Combining the bounds}

\label{sec:combine} Because \eqref{eq:idea1} holds at every SNR, \new{for the
exponential input} the quantity
\[
\max\{0,\ \mathcal{G}(H)-D,\ \tfrac{1}{2}\ln\gamma(H)-D+J(H)\}
\]
is a valid lower bound, tighter than either edge alone. The two edges are
complementary. The entropy-based edge \eqref{eq:idea1} carries the factor
$\tfrac{1}{2}\ln\gamma(H)$ and so diverges as $\gamma\rightarrow0$, which
leaves $\mathcal{G}-D$ the useful edge at low SNR. At high SNR\new{, when shot noise dominates,} it exceeds
$\mathcal{G}-D$ by $\gamma_{\mathrm{E}}/2\approx0.289$~nats, narrowing the
high-SNR bracket from $D+\gamma_{\mathrm{E}}/2$ ($1.02$~bits) to $D$ ($0.604$~bits).

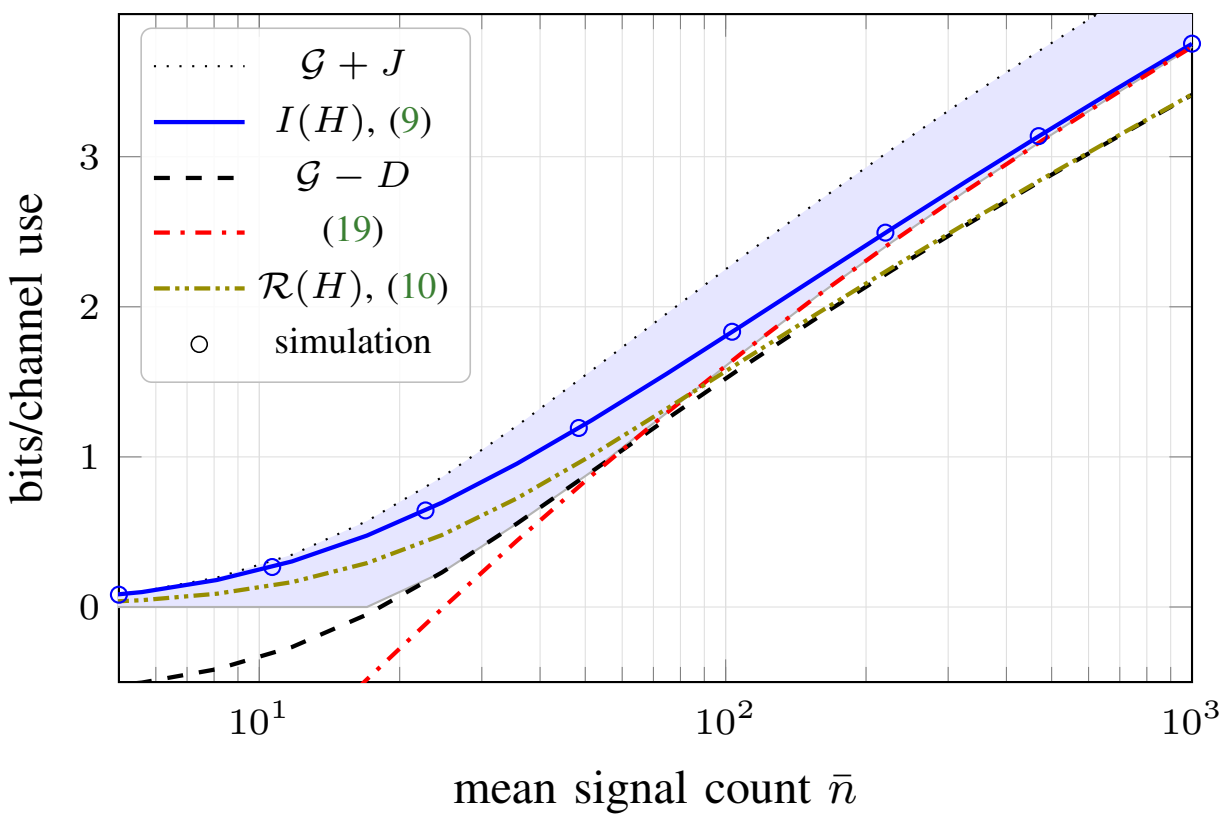
\begin{figure}[t]
\centering
\begin{tikzpicture}
\begin{semilogxaxis}[fso,width=0.98\columnwidth,height=6cm,
  xlabel={mean signal count $\bar n$},ylabel={bits/channel use},
  legend style={at={(0.02,0.98)},anchor=north west},
  xmin=5,xmax=1000,ymin=-0.5,ymax=3.95,
  ]
\addplot[name path=upper,thin,black,dotted] table[x=nbar,y=GpJ]{photon_nofading.dat};
\addplot[name path=lower,thin,black!30,forget plot] table[x=nbar,y=best]{photon_nofading.dat};
\addplot[blue!10,forget plot] fill between[of=upper and lower];
\addplot[thick,blue] table[x=nbar,y=Itrue]{photon_nofading.dat};
\addplot[thick,black,dashed] table[x=nbar,y=GmD]{photon_nofading.dat};
\addplot[thick,red,dash dot] table[x=nbar,y=idea1]{photon_nofading.dat};
\addplot[thick,olive,densely dash dot dot] table[x=nbar,y=Rnaive]{photon_nofading.dat};
\addplot[fso sim,blue,forget plot] table[x=nbar,y=I]{photon_nofading_mc.dat};
\addlegendimage{fso sim,black}
\legend{$\Gbar+J$,$I(H)$\text{, }\eqref{eq:IH},$\Gbar-D$,\eqref{eq:idea1},$\mathcal{R}(H)$\text{, }\eqref{eq:Rdef},simulation}
\end{semilogxaxis}
\end{tikzpicture}\caption{Per-fade bounds against mean
signal count $\bar{n}$, deterministic channel $H\equiv N=4$\new{, exponential input} ($k_{A}{=}0.7$,
$K_{b}{=}50$, $\sigma_{\mathrm{th}}^{2}{=}10^{4}$, $M{=}20$). \new{All curves
are in bits (the quantities in nats divided by $\ln2$).}}%
\label{fig:photonaxis}%
\end{figure}

Fig.~\ref{fig:photonaxis} examines\new{, for the exponential input,} the accuracy of these bounds against the
physical signal count $\bar{n}$, through the photon-counting path $a=\bar{n}^{2}$, $b=F(M)\bar{n}$, on the deterministic channel $H\equiv N$. \new{We
plot $I(H)$, the edges of Theorem~\ref{thm:sandwich}, the edge
\eqref{eq:idea1} and $\mathcal{R}(H)$ of \eqref{eq:Rdef} against $\bar n$. $I(H)$ is computed by quadrature and checked by simulation, $J(H)$ is \eqref{eq:Jclosed}, and the
shaded band is the bracket of Section~\ref{sec:combine}. We observe that $I(H)$ lies in the band, close to the upper edge at low $\bar n$ and to
\eqref{eq:idea1} at high $\bar n$; that both lower edges are negative at low
$\bar n$, where the band is clipped at zero; that \eqref{eq:idea1} overtakes
$\mathcal{G}-D$ at moderate $\bar n$; and that $\mathcal{R}(H)$ meets $\mathcal{G}-D$
at high $\bar n$. At low $\bar n$ the floor dominates, \new{and $J$ is small compared with $\mathcal{G}$ at these parameters,} so $I(H)\approx\mathcal{G}(H)$. A negative lower bound is true but gives no
information: $\mathcal{G}-D<0$ when $\mathcal{G}<D$, and \eqref{eq:idea1}
contains $\frac12\ln\gamma$, which tends to $-\infty$ as $\gamma\to0$. Edge
\eqref{eq:idea1} exceeds $\mathcal{G}-D$ once $J>\frac12\ln(1+1/\gamma)$, and
$J$ rises to $\gamma_{\mathrm{E}}/2$ as shot noise takes over. At high $\bar n$, $I(H)$ approaches \eqref{eq:idea1}, as expected: the only inequality in the proof of Proposition~\ref{prop:idea1}, $h(Y)\ge h(S)$, becomes an equality when the noise is small compared with the spread of $S$. The \new{width of the band} tends to $D$. $\mathcal{R}(H)$ tends to $\frac12\ln\gamma-D$, the
high-SNR form of $\mathcal{G}-D$, but it is proved only for signal-independent
noise (Lemma~\ref{lem:epi}); \eqref{eq:idea1} lies above it by $J(H)$.
For the peak-constrained input of Corollary~\ref{cor:peak}, the high-SNR width
of the same bracket is $D_{X}$, which depends only on $A$: it falls from
$0.604$~bits as $A\to\infty$ to $0.255$~bits at the uniform input $A=2$. A
tighter peak limit therefore narrows the bracket, but it also lowers the
rate, because $v<1$ scales the SNR ($v=1/3$ at $A=2$).}
Section~\ref{sec:design} reports the ergodic behaviour of the same quantities.

\section{Gain-MGF Representation and Ergodic Analysis}

\label{sec:analysis}
This section evaluates the ergodic average of the envelope $\mathcal{G}(H)$
of Section~\ref{sec:rates}. Throughout we work in \emph{nats}, writing
$\bar{\mathcal{G}}\triangleq\mathbb{E}[\mathcal{G}(H)]$. By Theorem~\ref{thm:sandwich}, $\bar{\mathcal{G}}-D\le\mathbb{E}[I(H)]\le\bar{\mathcal{G}}+\mathbb{E}[J]$. Since $\gamma(H)$ is rational in $H$, neither the PDF nor the MGF of the SNR is available in closed form, so we write every result through the three roots of one factorisation.

\subsection{The three roots}

\label{sec:roots} Factor the numerator and denominator of $1+\gamma(H)$, with $\gamma(H)$ from \eqref{eq:geff3}:
\begin{equation}
aH^{2}+bH+Nc=a(H+\rho_{1})(H+\rho_{2}),\quad bH+Nc=b(H+\rho_{3}),
\label{eq:factorisation}%
\end{equation}
\begin{equation}
\rho_{1,2}=\frac{b\mp\sqrt{\,b^{2}-4aNc\,}}{2a},\qquad\rho_{3}=\frac{Nc}{b},
\label{eq:roots}%
\end{equation}
the pair $\rho_{1,2}=\mu\pm j\omega$ being complex conjugate when $b^{2}<4aNc$. The roots
obey the compact relations
\begin{equation}
\rho_{1}+\rho_{2}=\frac{b}{a},\qquad\rho_{1}\rho_{2}=\frac{Nc}{a},\qquad
\rho_{3}=\frac{\rho_{1}\rho_{2}}{\rho_{1}+\rho_{2}}. \label{eq:root_relations}%
\end{equation}
Each of the three combinations has a direct physical reading. The sum $\rho_{1}+\rho_{2}=b/a$ is the shot-noise level relative to the signal power, and the product $\rho_{1}\rho_{2}=Nc/a$ is the total noise floor relative to the signal power. Their ratio $\rho_{3}=Nc/b$ is the \emph{crossover gain}, where shot noise and floor are equal; the link is floor-limited for $H<\rho_{3}$ and shot-limited for $H>\rho_{3}$.

Their reciprocals, $a/b=\bar n/F$ (the quantum limit $\bar n$ at $M=1$) and $a/(Nc)$, are the classical shot-limited and floor-limited SNRs~\cite{Personick1971,GagliardiKarp}. The SNR takes the root form
\begin{equation}
\gamma(H)=\frac{aH^{2}}{bH+Nc}=\frac{H^{2}}{(\rho_{1}+\rho_{2})(H+\rho_{3})}.
\label{eq:snr_root}%
\end{equation}
 \new{For an input of
Theorem~\ref{thm:sandwich} with variance $v$, this subsection and Lemma~\ref{lem:mgf}
below hold with $a$ read as $av$: $\rho_{1}$ and $\rho_{2}$ follow from \eqref{eq:root_relations} with $av$ in place of $a$,
$\rho_{3}=Nc/b$ does not change, and \eqref{eq:snr_root} gives $v\gamma(H)$.
We write $\bar{\mathcal{G}}_{X}\triangleq\mathbb{E}[\mathcal{G}_{X}(H)]$.}

\subsection{Gain-MGF single-integral representation}

\label{sec:mgf-lemma} The next lemma applies an integral representation of the
logarithm~\cite{Hamdi2010 } to the rational SNR. It writes the average of $\ln(1+\gamma(H))$ as one integral of the MGF of $H$, so we need the statistics of $H$, which are easy to obtain, and not those of the SNR, which are not.

\begin{lemma}
[APD gain-MGF representation]\label{lem:mgf} Let $H\ge0$ with $\mathbb{E}%
[H]<\infty$ (strict positivity is needed only later, for $\mathbb{E}[\ln H]$
and negative moments), let $a,b,c>0$, and let $\mathcal{M}_{H}(z)=\mathbb{E}%
[e^{-zH}]$ be the MGF of the combined gain, evaluated at negative argument
(its Laplace transform). Define the three-root kernel
\begin{equation}
K(z)=e^{-\rho_{1}z}+e^{-\rho_{2}z}-e^{-\rho_{3}z}, \label{eq:kernel}%
\end{equation}
which is real-valued for all $z>0$ (the conjugate pair contributes $2e^{-\mu
z}\cos\omega z$). Then the ergodic envelope is
\begin{equation}
\bar{\mathcal{G}}=\mathbb{E}\!\Big[\tfrac12\ln\!\Big(1+\frac{aH^{2}}{bH+Nc}
\Big)\Big] =\tfrac12\!\int_{0}^{\infty}\!\frac{K(z)}{z}\bigl(1-\mathcal{M}%
_{H}(z)\bigr) \,\mathrm{d}z, \label{eq:mgf_rate}%
\end{equation}
in nats. This admits an equivalent, absolutely convergent single integral, the
two forms differing by an integral that vanishes because $(\rho_{1}+\rho
_{2})\rho_{3}=\rho_{1}\rho_{2}$ by \eqref{eq:root_relations}:
\begin{equation}
\bar{\mathcal{G}}=\tfrac12\int_{0}^{\infty}\frac{1}{z}\bigl(e^{-(\rho_{1}%
+\rho_{2})z}-K(z)\,\mathcal{M}_{H}(z)\bigr)\,\,\mathrm{d}z, \label{eq:mgf_reg}%
\end{equation}
in which \new{$\mathcal{M}_{H}(z)$ damps the slowly decaying
terms of $K(z)$} \new{(Section~\ref{sec:quadrature} discusses the
quadrature)}.
\end{lemma}

\begin{IEEEproof}
The factorisation \eqref{eq:factorisation} resolves $\ln(1+\gamma(H))$ into
the three shifted logarithms $\ln(H+\rho_1)+\ln(H+\rho_2)-\ln(H+\rho_3)$.
Each root has $\Re(\rho_k)>0$, so the representation of~\cite{Hamdi2010},
$\ln(H+\rho)=\ln\rho+\int_0^\infty z^{-1}e^{-\rho z}(1-e^{-Hz})\mathrm dz$,
applies to each. The constants cancel exactly, since
$(\rho_1+\rho_2)\rho_3=\rho_1\rho_2$ by \eqref{eq:root_relations}, leaving
the kernel $K(z)$ with no residual term; taking $\mathbb{E}_H[\cdot]$ then
replaces $e^{-Hz}$ by $\mathcal{M}_H(z)$, the interchange following as
in~\cite{Hamdi2010}. The folded form \eqref{eq:mgf_reg} follows by adding
$\int_0^\infty z^{-1}[e^{-(\rho_1+\rho_2)z}-K(z)]\,\mathrm dz$, which
vanishes: grouping the four exponentials into
\begin{equation}
e^{-(\rho_1+\rho_2)z}-K(z)=\bigl[e^{-(\rho_1+\rho_2)z}-e^{-\rho_1z}\bigr]
+\bigl[e^{-\rho_3z}-e^{-\rho_2z}\bigr],
\label{eq:appA_zero}
\end{equation}
and applying $\int_0^\infty(e^{-pz}-e^{-qz})z^{-1}\mathrm dz=\ln(q/p)$ to
each gives $\ln[\rho_1/(\rho_1+\rho_2)]+\ln(\rho_2/\rho_3)
=\ln[\rho_1\rho_2/((\rho_1+\rho_2)\rho_3)]=\ln1=0$ by
\eqref{eq:root_relations}. 
\end{IEEEproof}

The representation is exact for this channel model and turns diversity
combining into a product of one-dimensional transforms. For independent (not
necessarily identical) apertures the gain-MGF factorises,
\begin{equation}
\mathcal{M}_{H}(z)=\mathbb{E}\bigl[e^{-z\sum_{i}h_{i}}\bigr]=\prod_{i=1}%
^{N}\mathcal{M}_{h_{i}}(z), \label{eq:mgf_factor}%
\end{equation}
so \eqref{eq:mgf_rate} handles \emph{arbitrary non-identical} apertures with
no joint or sum irradiance PDF.  The representation extends directly to
correlated apertures too, whenever the joint MGF is available\new{;
Section~\ref{sec:corr} treats two correlation models}.

The same gain-MGF device extends to the bound of
Proposition~\ref{prop:idea1}\new{, once averaged over $H$. Define, in \emph{nats},}
\begin{equation}
\new{\bar{\mathcal{F}}_{X}}\;\triangleq\;\mathbb{E}\Bigl[\tfrac{1}{2}\ln\new{(v\gamma
(H))}+\new{J_{X}}(H)\Bigr]. \label{eq:Fdef}%
\end{equation}
\new{Apart from $v$, the input enters $\bar{\mathcal{F}}_{X}$ only through its transform}
\begin{equation}
g_{X}(u)\triangleq\mathbb{E}_{X}\bigl[e^{-u/X}\bigr].
\label{eq:gX}%
\end{equation}
\new{We have:}

\new{1) For the unit-mean exponential input, $g_{X}=g$ with}
\begin{equation}
g(u)\triangleq2\sqrt{u}\,\mathrm{K}_{1}(2\sqrt{u}),
\label{eq:gexp}%
\end{equation}
where $\mathrm{K}_{1}$ is the modified Bessel function of the second kind of
order one~\cite[\S 3.471]{GradshteynRyzhik}.

\new{2) For the peak-constrained input \eqref{eq:truncexp},
\begin{equation}
g_{X}(u)=\frac{1}{Z}\int_{0}^{A}e^{-\lambda x-u/x}\,\mathrm{d}x,
\label{eq:gpeak}%
\end{equation}
a finite integral. For the uniform input ($A=2$) it is
$g_{X}(u)=e^{-u/2}-\frac{u}{2}\mathrm{E}_{1}(u/2)$, with
$\mathrm{E}_{1}(x)=\int_{x}^{\infty}t^{-1}e^{-t}\,\mathrm{d}t$ the exponential
integral~\cite[\S 8.21]{GradshteynRyzhik}.}

\new{With the root form $bH+Nc=b(H+\rho_{3})$ and
$\ln(HX+\rho_{3})=\ln X+\ln(H+\rho_{3}/X)$, applying \cite{Hamdi2010} termwise
to $\ln(H+\rho_{3})$ and $\ln(HX+\rho_{3})$, and replacing $e^{-zH}$ by
$\mathcal{M}_{H}(z)$, gives}
\begin{align}
\mathbb{E}[\new{J_{X}}(H)]=\tfrac{1}{2}\int_{0}^{\infty}\frac{1}{z}\Bigl(  &
e^{-z}-\new{g_{X}}(z)\nonumber\\
&  -\bigl(e^{-z\rho_{3}}-\new{g_{X}}(\rho_{3}z)\bigr)\mathcal{M}_{H}(z)\Bigr)\mathrm{d}%
z, \label{eq:EJ}%
\end{align}
\new{and, by the same route applied to}
$\ln\new{(v\gamma(H))}=2\ln H-\ln(H+\rho_{3})-\ln(\rho_{1}+\rho_{2})$,
\begin{equation}
\mathbb{E}[\ln\new{(v\gamma(H))}]=\int_{0}^{\infty}\frac{1}{z}\Bigl(e^{-z(\rho_{1}%
+\rho_{2})}-\bigl(2-e^{-z\rho_{3}}\bigr)\mathcal{M}_{H}(z)\Bigr)\mathrm{d}z.
\label{eq:Elngamma}%
\end{equation}
\new{By Frullani's integral the first term of \eqref{eq:EJ} is
$-\frac12\mathbb{E}[\ln X]$, so \eqref{eq:EJ} needs $\mathbb{E}[\ln X]>-\infty$.
}
Halving \eqref{eq:Elngamma} and adding \eqref{eq:EJ}, the terms carrying
$e^{-z\rho_{3}}\mathcal{M}_{H}(z)$ cancel exactly. What remains is the single
integral, in nats,
\begin{align}
\new{\bar{\mathcal{F}}_{X}}  &  =\tfrac{1}{2}\int_{0}^{\infty}\frac{1}{z}%
\Bigl[e^{-z(\rho_{1}+\rho_{2})}+e^{-z}-\new{g_{X}}(z)\nonumber\\
&  \qquad-\bigl(2-\new{g_{X}}(\rho_{3}z)\bigr)\mathcal{M}_{H}(z)\Bigr]\,\mathrm{d}z
\label{eq:Frate}%
\end{align}
with the same \new{$g_{X}$} evaluated at two arguments\new{; for the
exponential input we write $\bar{\mathcal{F}}$ and $\mathbb{E}[J]$ ($g_{X}=g$)}. \new{Then} $\bar{\mathcal{G}}$ (via \eqref{eq:mgf_reg})
and $\bar{\mathcal{F}}$ are single integrals in the roots,
$\mathcal{M}_{H}(z)$ \new{and, for $\bar{\mathcal{F}}$, $g$. Our} ergodic lower bound, used throughout Sections~\ref{sec:mellin-full}%
--\ref{sec:design}\new{, is}
\begin{equation}
\bar{\mathcal{R}}_{L}\;\triangleq\;\max\bigl\{0,\ \bar{\mathcal{G}}-D,\ \bar{\mathcal{F}}-D\bigr\},\qquad\mathbb{E}[I(H)]\ \geq\ \bar{\mathcal{R}}_{L}.
\label{eq:ergo_combined}%
\end{equation}
This is the max of two proven,
\new{single-integral} quantities rather than a new derivation, since each edge
\new{is a lower bound on $I(H)$ for every $H$}. It is \new{at most
$\mathbb{E}[\max\{0,\mathcal{G}-D,\frac12\ln\gamma-D+J\}]$, the average of the
per-fade maximum, which would need the per-fade crossover of the two edges}.
\new{For any input of Theorem~\ref{thm:sandwich} with a density and
$\mathbb{E}[\ln X]>-\infty$, such as the peak-constrained input of
Corollary~\ref{cor:peak}, the same steps give
\begin{equation}
\max\{0,\bar{\mathcal{G}}_{X}-D_{X},\bar{\mathcal{F}}_{X}-D_{X}\}\le\mathbb{E}[I(H)]
\le\bar{\mathcal{G}}_{X}+\mathbb{E}[J_{X}(H)].
\label{eq:ergo_general}%
\end{equation}}

A ceiling needs no integral: \new{if $\mathbb{E}[\ln X]>-\infty$,
\begin{equation}
0\ \le\ J_{X}(H)\ \le\ -\tfrac12\,\mathbb{E}[\ln X]\quad\text{for every }H,
\label{eq:Jcap}%
\end{equation}
by Jensen's inequality for the concave map $x\mapsto\ln((u+1)x/(ux+1))$,
$u=bH/(Nc)$, which vanishes at $x=1$. So
\begin{equation}
\mathbb{E}[I(H)]\ \le\ \bar{\mathcal{G}}_{X}-\tfrac12\,\mathbb{E}[\ln X]
\label{eq:Ecap}%
\end{equation}}
for every fading law and every device\new{; for the exponential input
$-\frac12\mathbb{E}[\ln X]=\gamma_{\mathrm{E}}/2$}.

\subsection{Noise-limited special case}

\label{sec:noiselim} When the shot term vanishes ($b\to0$), the SNR becomes the quadratic $\gamma(H)=aH^{2}/Nc$, and the kernel becomes simpler. This is the noise-limited
idealisation of Lemma~\ref{lem:epi}. It is not the physical $M=1$ receiver,
which still has $b=\bar n>0$; the idealisation sets $b=0$ and so removes the
signal-dependent term altogether.

\begin{lemma}
[Noise-limited representation]\label{lem:noiselim} As $b\rightarrow0$, the
roots \eqref{eq:roots} tend to $\rho_{3}\rightarrow\infty$ and to a purely
imaginary conjugate pair $\rho_{1,2}=\mp j\sqrt{\rho_{1}\rho_{2}}$, with the
product $\rho_{1}\rho_{2}=Nc/a$ remaining finite and real while $\rho_{1}%
+\rho_{2}\rightarrow0$. The kernel \eqref{eq:kernel} degenerates to
\begin{equation}
K(z)=2\cos\!\bigl(\sqrt{\rho_{1}\rho_{2}}\,z\bigr). \label{eq:noiselim_kernel}%
\end{equation}
The ergodic envelope is
\begin{equation}
\bar{\mathcal{G}}=\mathbb{E}\!\Big[\tfrac12\ln\!\bigl(1+\tfrac{H^{2}}{\rho
_{1}\rho_{2}}\bigr)\Big] =\!\int_{0}^{\infty}\!\frac{\cos\!\bigl(\sqrt
{\rho_{1}\rho_{2}}\,z\bigr)}{z} \bigl(1-\mathcal{M}_{H}(z)\bigr)\,\mathrm{d}z
\label{eq:noiselim_rate}%
\end{equation}
which is conditionally convergent. The folded form \eqref{eq:mgf_reg} does not
survive the limit (its reference $e^{-(\rho_{1}+\rho_{2})z}\rightarrow1$). The
correct noise-limited analogue, from the Frullani-type identity $\int%
_{0}^{\infty}z^{-1}(e^{-pz}-\cos qz)\,\,\mathrm{d}z=\ln(q/p)$%
~\cite[\S 3.951.3]{GradshteynRyzhik} with $p=q=\sqrt{\rho_{1}\rho_{2}}$ (so
the constant vanishes), is
\begin{equation}
\bar{\mathcal{G}}=\tfrac12\int_{0}^{\infty}\frac{2}{z}\Bigl(e^{-\sqrt{\rho
_{1}\rho_{2}}\,z}-\cos\!\bigl(\sqrt{\rho_{1}\rho_{2}}\,z\bigr)\mathcal{M}%
_{H}(z)\Bigr)\,\mathrm{d}z, \label{eq:noiselim_reg}%
\end{equation}
which converges absolutely whenever $\int_{1}^{\infty}z^{-1}\mathcal{M}%
_{H}(z)\,\mathrm{d}z<\infty$, a condition on the lower tail of $H$ that holds for the laws used here\new{; it fails with a point mass at $H=0$, which for $b>0$ Lemma~\ref{lem:mgf} handles (Section~\ref{sec:peakres})}.
Equation~\eqref{eq:noiselim_reg} is the form used for computation.
\end{lemma}

\begin{IEEEproof}
Set $b=0$ in \eqref{eq:roots}: $\rho_3=Nc/b\to\infty$ removes the $%
e^{-\rho_3 z}$ term of \eqref{eq:kernel}, while $\rho_{1,2}\to\mp j\sqrt{%
\rho_1\rho_2}$ (purely imaginary, since $b^2<4aNc$), giving $e^{-\rho_1
z}+e^{-\rho_2 z}=2\cos(\sqrt{\rho_1\rho_2}\,z)$; the SNR root form %
\eqref{eq:snr_root} reduces to $H^2/(\rho_1\rho_2)$ as $\rho_1+\rho_2\to0$
with $(\rho_1+\rho_2)(H+\rho_3)\to\rho_1\rho_2$. The rate follows from Lemma~%
\ref{lem:mgf} in the limit.
\end{IEEEproof}

\new{For equal-gain combining, \cite[Eq.~(21)]{YilmazAlouini2012} finds this average, through Mittag-Leffler functions, as an integral of the derivative of the joint MGF; \eqref{eq:noiselim_rate}
needs only the MGF itself.}

\subsection{Turbulence models and correlated apertures}

\label{sec:turbulence} Atmospheric turbulence induces random fluctuations of
the received irradiance (scintillation); the scintillation index $\sigma
_{I}^{2}=\mathrm{Var}(h)/\mathbb{E}[h]^{2}$ measures their
strength~\cite{Andrews}. The gain-MGF route of Lemma~\ref{lem:mgf} depends on
the fading law only through $\mathcal{M}_{h}(z)$. Every \new{ergodic} result of
this paper therefore transfers unchanged to any turbulence model with a
computable MGF.

\emph{Gamma--gamma} fading, used as the default throughout this paper, models
the irradiance as the product $h=WV$ of independent large- and small-scale gamma fluctuations, where $W\sim\Gamma(\alpha,\alpha)$ and $V\sim\Gamma(\beta,\beta)$ in shape--rate notation. Thus, $\mathbb{E}[W]=\mathbb{E}[V]=\mathbb{E}[h]=1$, and the scintillation index is
\begin{equation}
\sigma_{I}^{2} = \frac{1}{\alpha} + \frac{1}{\beta} + \frac{1}{\alpha\beta
}.\label{eq:scint}%
\end{equation}

Conditioning on the large-scale factor gives $\mathbb{E}[e^{-zh}\mid W]=(1+zW/\beta)^{-\beta}$, so that $\mathcal{M}_{h}(z)$ is a gamma
average of a binomial. Writing that binomial as a Meijer-$G$ function, via
$_{1}F_{0}$ in~\cite[Eq.~(9.34.8)]{GradshteynRyzhik}, and evaluating the
resulting integral with~\cite[Eq.~(7.813.1)]{GradshteynRyzhik} gives the
unit-mean per-branch gain transform
\begin{equation}
\mathcal{M}_{h}(z) = \frac{1}{\Gamma(\alpha)\Gamma(\beta)} G_{1,2}%
^{2,1}\!\left(  \frac{\alpha\beta}{z} \,\middle|\,
\begin{matrix}
1\\
\alpha,\;\beta
\end{matrix}
\right) , \qquad z>0,\label{eq:ggmgf}%
\end{equation}
the reciprocal argument $\alpha\beta/z$ following from~\cite[Eq.~(9.31.2)]{GradshteynRyzhik}.
Equation~\eqref{eq:ggmgf} \new{is the special case of the gamma--gamma SNR MGF
in~\cite[Eq.~(17)]{Ansari2016} with heterodyne detection, no pointing
errors and unit average SNR.}

The $\beta=1$ specialisation of \eqref{eq:ggmgf} gives \emph{K-distribution}
fading. \emph{Log-normal} fading, $h=\exp(\sigma Z-\sigma^{2}/2)$ with
$Z\sim\mathcal{N}(0,1)$ and $\sigma^{2}=\ln(1+\sigma_{I}^{2})$~\cite{Andrews},
has no closed-form MGF, but
\begin{equation}
\mathcal{M}_{h}(z)=\mathbb{E}_{Z}\bigl[e^{-z\exp(\sigma Z-\sigma^{2}%
/2)}\bigr] \label{eq:lognormalmgf}%
\end{equation}
is a one-dimensional Gaussian integral, evaluated by Gauss--Hermite
quadrature. Any other positive-gain law enters the same way, through its
branch transform alone.

\label{sec:corr} We used independence only to factorise the gain transform in
\eqref{eq:mgf_factor}. Lemma~\ref{lem:mgf} itself requires nothing beyond
$\mathcal{M}_{H}(z)$, so it applies verbatim to correlated arrays whenever the
transform of the \emph{aggregate} gain is available. This is a weaker requirement than the PDF route, which needs the density of the correlated sum and so uses an approximation: a fitted gamma--gamma or moment-matched law\new{, derived for independent sums~\cite{Chatzidiamantis2011} and extended to correlated sums~\cite{Pham2018}}, or a Green's matrix series~\cite{Zhang2018corr}.

\subsubsection{Log-normal}

The aggregate transform is available with no distributional approximation.
Write the correlated branches as $h_{i}=\exp(\sigma Z_{i}-\sigma^{2}/2)$ with
$Z\sim\mathcal{N}(\mathbf{0},\mathbf{R})$, and diagonalise $\mathbf{R}%
=\mathbf{Q}\boldsymbol{\Lambda}\mathbf{Q}^{\mathsf{T}}$ so that $Z=\mathbf{Q}%
\boldsymbol{\Lambda}^{1/2}\boldsymbol{\xi}$ with $\boldsymbol{\xi}$ a vector
of \emph{independent} standard normals \new{($Z,\boldsymbol{\xi}\in\mathbb{R}^{N}$;
$\mathbf{R},\mathbf{Q},\boldsymbol{\Lambda}\in\mathbb{R}^{N\times N}$)}. The transform is then an expectation
over independent Gaussians,
\begin{equation}
\mathcal{M}_{H}(z)=\mathbb{E}_{\boldsymbol{\xi}}\Bigl[\exp\Bigl(-z\sum
_{i=1}^{N} e^{\,\sigma[\mathbf{Q}\boldsymbol{\Lambda}^{1/2}\boldsymbol{\xi
}]_{i}-\sigma^{2}/2} \Bigr)\Bigr] \label{eq:corrmgf}%
\end{equation}
which an $n$-point Gauss--Hermite rule $\{t_{k},\nu_{k}\}$ renders as the finite
sum
\begin{equation}
\mathcal{M}_{H}(z)\simeq\!\!\sum_{\mathbf{k}\in\{1,\dots,n\}^{N}}\!\!\!\!
\nu_{\mathbf{k}}\, \exp\Bigl(-z\sum_{i=1}^{N}e^{\,\sigma u_{i}(\mathbf{k}%
)-\sigma^{2}/2}\Bigr), \label{eq:corrmgf_gh}%
\end{equation}
where $\mathbf{u}(\mathbf{k})=\sqrt2\,\mathbf{Q}\boldsymbol{\Lambda}%
^{1/2}\mathbf{t}_{\mathbf{k}}$, $\mathbf{t}_{\mathbf{k}}=(t_{k_{1}}%
,\dots,t_{k_{N}})$ and $\nu_{\mathbf{k}}=\prod_{m}\nu_{k_{m}}/\sqrt\pi$. Only
eigendirections with non-negligible $\lambda_{m}$ matter, so the effective
dimension is the numerical rank of $\mathbf{R}$ rather than $N$. For the
equicorrelated case $\mathbf{R}=(1-\varrho)\mathbf{I}+\varrho\mathbf{11}%
^{\mathsf{T}}$, where $\varrho$ is the common correlation of the Gaussian
log-irradiances, the matrix has full rank but only \emph{two distinct}
eigenvalues: $1+(N-1)\varrho$ once, and $1-\varrho$ with multiplicity $N-1$.
The corresponding shared-factor representation $Z_{i}=\sqrt\varrho
\,Z_{0}+\sqrt{1-\varrho}\,\xi_{i}$ makes the branches conditionally
i.i.d.\ given $Z_{0}$, so \eqref{eq:corrmgf_gh} collapses to two nested
$n$-point sums at a cost independent of the aperture count:
\begin{equation}
\mathcal{M}_{H}(z)\new{\simeq}\sum_{j=1}^{n}\frac{\nu_{j}}{\sqrt\pi}\Bigl[\sum_{k=1}^{n}
\frac{\nu_{k}}{\sqrt\pi}\,e^{-z\,\tilde h_{jk}}\Bigr]^{N},
\label{eq:corrmgf_equi}%
\end{equation}
with $\tilde h_{jk}=\exp\bigl(\sigma\sqrt2\,(\sqrt\varrho\,t_{j}%
+\sqrt{1-\varrho}\,t_{k})-\sigma^{2}/2\bigr)$ the branch gain at node $(j,k)$.
Here $\varrho$ is the correlation of the underlying Gaussian log-irradiances;
the corresponding irradiance correlation is $\varrho_{h}=(e^{\sigma^{2}%
\varrho}-1)/(e^{\sigma^{2}}-1)$. The shared-factor form covers $\varrho
\in[0,1]$; the negative equicorrelation admissible for $N>2$ requires the
general eigen-decomposition \eqref{eq:corrmgf_gh}. The outer sum runs over the
shared large-scale component and the inner over the per-branch small-scale
one. Both sums are ready to substitute into \eqref{eq:mgf_reg}, and $n=8$
already gives \new{agreement with simulation within its statistical error} at the parameters used here.

\subsubsection{Gamma--gamma}

The same device covers the paper's primary turbulence model. The Gaussian and
the gamma law are both infinitely divisible, so each admits a
shared-plus-independent additive split that reproduces a prescribed
equicorrelation exactly. For the gamma distribution, we use the shape--rate
notation $\Gamma(k,\lambda)$. The split is $W_{i}=W_{0}+W_{i}^{\prime}$, where
$W_{0}\sim\Gamma(\alpha\varrho,\alpha)$ and $W_{i}^{\prime}\sim\Gamma
(\alpha(1-\varrho),\alpha)$. This leaves each $W_{i}\sim\Gamma(\alpha,\alpha)$
with unit mean and induces $\operatorname{Corr}(W_{i},W_{j})=\varrho$
~\cite{Royen1991}. Here $\varrho$ is the correlation coefficient of the
\emph{large-scale} gamma component $W_{i}$, not of the irradiance itself. With
independent small-scale factors $V_{i}$, the induced correlation of
$h_{i}=W_{i}V_{i}$ is smaller: $\mathrm{Corr}(h_{i},h_{j})=\beta
\varrho/(\alpha+\beta+1)$\new{~\cite[Eq.~(12)]{AlvarezRoa2022}}. This mirrors the log-normal case above, where
$\varrho$ is a log-irradiance correlation rather than an irradiance
correlation. We apply this split to the large-scale factor -- the physically
coherent component, since the small-scale factors $V_{i}\sim\Gamma(\beta
,\beta)$ decorrelate over much shorter distances~\cite{Anguita2007,Khalighi2009}.
Conditioning on $W_{0}$ leaves the branches independent, so $\mathcal{M}%
_{H}(z)=\mathbb{E}_{W_{0}}[\Phi(z,W_{0})^{N}]$ with $\Phi(z,x)=\mathbb{E}%
_{W^{\prime}}[(1+z(x+W^{\prime})/\beta)^{-\beta}]$. The inner expectation is
the same object as \eqref{eq:ggmgf} and so has the same Meijer-$G$ form,
\begin{equation}
\Phi(z,x)=\frac{\tau^{-\beta}}{\Gamma(\alpha(1-\varrho))\Gamma(\beta)}%
\,G_{1,2}^{2,1}\!\left(  \chi\,\middle|\,%
\begin{matrix}
1\\
\alpha(1-\varrho),\;\beta
\end{matrix}
\right)  \label{eq:corrgg_closed}%
\end{equation}
with $\tau=1+zx/\beta$ and $\chi=\alpha\beta\tau/z$. The outer expectation is a
gamma average, which an $n$-point generalised Gauss--Laguerre rule
$\{\zeta_{k},\varpi_{k}\}$ of order $\alpha\varrho-1$ turns into
\begin{equation}
\mathcal{M}_{H}(z)\simeq\frac{1}{\Gamma(\alpha\varrho)}\sum_{k=1}^{n}%
\varpi_{k}\,\Phi\!\bigl(z,\zeta_{k}/\alpha\bigr)^{N}. \label{eq:corrgg}%
\end{equation}

No approximation to the law of the correlated sum is made.

\begin{newpart}
\emph{Exponential decay with distance.} For apertures on a line with spacing
$d$, a common model is $\mathrm{Corr}(W_{i},W_{j})=\varrho^{|i-j|}$~\cite{Peppas2011,AlvarezRoa2022},
where $\varrho$, the correlation of adjacent apertures, falls as $d$ grows, for
example $\varrho=e^{-d/d_{c}}$ with $d_{c}$ the correlation length. Its correlation matrix is a
Green's matrix, so the construction of~\cite{Zhang2018corr} is exact for this
model. With independent small-scale factors $V_{i}$ as above, the joint MGF of
$(h_{1},\ldots,h_{N})$ is an $(N-1)$-fold series of Meijer-$G$ functions with
positive terms~\cite[Cor.~2]{Zhang2018corr}, which for this model is the
series of~\cite[Eq.~(10)]{Peppas2011}. Setting all its arguments equal to $z$
gives $\mathcal{M}_{H}(z)$, which goes into \eqref{eq:mgf_reg} as before. The
terms decay more slowly as $\varrho$ grows, so we use this series for a small
number of apertures\new{, and check its truncation against a longer one}.
\end{newpart}

\begin{newpart}
\subsection{Maximal-ratio combining}

\label{sec:mrc} With CSI, the branch outputs can be weighted after detection,
$\mathbf{w}=[w_{1},\ldots,w_{N}]^{T}\in\mathbb{R}_{+}^{N}$. Each weight scales
the noise of its branch as well as its signal, so the SNR is
\begin{equation}
\gamma(\mathbf{w})=\frac{a\bigl(\sum_{i}w_{i}h_{i}\bigr)^{2}}{\sum_{i}w_{i}^{2}
(bh_{i}+c)}, \label{eq:gamma_w}%
\end{equation}
and equal weights give \eqref{eq:geff3}. The maximum, at $w_{i}\propto
h_{i}/(bh_{i}+c)$, is the sum of the branch
SNRs~\cite[Eq.~(4.8.5)]{GagliardiKarp},~\cite{SimonAlouini},
\begin{equation}
\Gamma=a\sum_{i=1}^{N}\frac{h_{i}^{2}}{bh_{i}+c}, \label{eq:Gamma_mrc}%
\end{equation}
which we call maximal-ratio combining (MRC), the counterpart of the optimal combining of~\cite{Navidpour2007}. Averaging
$\frac12\ln(1+\Gamma)$ directly needs the law of each $h_{i}$; the following
bracket removes that need.

\begin{proposition}
[MRC bracket]\label{prop:mrc} For every realisation of the fades,
\begin{equation}
\frac{aH^{2}}{bH+Nc}\ \le\ \Gamma\ \le\ \frac{aH^{2}}{bH+c}.
\label{eq:mrc_bracket}%
\end{equation}
\end{proposition}

\begin{IEEEproof}
The left side is the Cauchy--Schwarz inequality
$\sum_{i}x_{i}^{2}/d_{i}\ge(\sum_{i}x_{i})^{2}/\sum_{i}d_{i}$ with $x_{i}=h_{i}$
and $d_{i}=bh_{i}+c$. For the right side, $f(h)=ah^{2}/(bh+c)$ has $f(h)/h$
increasing, so $f(h_{i})\le(h_{i}/H)f(H)$; summing over $i$ gives
$\Gamma\le f(H)$.
\end{IEEEproof}

Both sides are \eqref{eq:geff3} with the floor $Nc$ or $c$, so
Lemma~\ref{lem:mgf} evaluates the bracket of the MRC envelope with the same
$\mathcal{M}_{H}$, for correlated and non-identical branches alike. When shot
noise dominates, both sides tend to $aH/b$ and MRC gains nothing; when the
floor dominates, the SNR gain is at most $N$. With fixed weights the noise
variance of the weighted sum stays affine in $X$, so Theorem~\ref{thm:sandwich}
also brackets the mutual information of the combiner output.
\end{newpart}

\section{Mellin Representation and Limiting Regimes}

\label{sec:mellin-full}

\subsection{The Mellin representation}

\label{sec:mellin-lemma} Lemma~\ref{lem:mgf} works with the gain MGF. It
factorises over the \emph{sum} $H=\sum_{i} h_{i}$, so it is the right tool for
aperture diversity. A Mellin-domain representation factorises over
\emph{products} instead. Writing $\mathcal{T}_{U}(s)\triangleq\mathbb{E}%
[U^{-s}]$ for the Mellin transform of a positive variable $U$, turbulence
irradiances are exactly such products: for $h=WV$ (large-scale times
small-scale, Section~\ref{sec:turbulence}), $\mathcal{T}_{h}(s)=\mathcal{T}%
_{W}(s) \mathcal{T}_{V}(s)$, and a third factor handles pointing error. So the Mellin form suits fading models that are products, and it gives the ergodic envelope in terms of the moments of $H$.
Existing Mellin capacity
analyses~\cite{Janaswamy2004Mellin} treat $\ln(1+\gamma)$
with $\gamma$ a scaled \emph{power} of the gain, for which one Mellin--Barnes
integral suffices. The rational APD SNR does not fit that template. The three-root factorisation \eqref{eq:factorisation} splits the logarithm into three shifted logarithms, each with a Mellin--Barnes form.

\begin{lemma}
[Mellin-transform representation]\label{lem:mellin} Let $\mathcal{T}%
_{H}(s)\triangleq\mathbb{E}[H^{-s}]$, analytic in the strip $-1<\Re
s<\beta_{H}$ (with $\beta_{H}$ the supremum of the orders $s$ for which
$\mathbb{E}[H^{-s}]$ is finite; all positive moments of $H$ exist for the
fading laws of Section~\ref{sec:turbulence}). Let $Q(s)\triangleq\rho_{1}%
^{s}+\rho_{2}^{s}-\rho_{3}^{s}$, with complex powers taken on the principal
branch, $\rho_{k}^{s}=e^{s\operatorname{Log}\rho_{k}}$, which is single-valued
since $\Re\rho_{k}>0$. For a conjugate pair the integrand is
conjugate-symmetric about the real axis, so the contour integral is real. Then
the ergodic envelope admits the single contour representation
\begin{equation}
\bar{\mathcal{G}}=\frac{1}{2}\cdot\frac{1}{2\pi j}\!\int_{\delta-j\infty
}^{\delta+j\infty}\! \frac{\Gamma(s)\Gamma(1-s)}{s}\,Q(s)\,\mathcal{T}%
_{H}(s)\,\mathrm{d}s, \label{eq:mellin_rate}%
\end{equation}
for $-1<\delta<0$. Shifting the contour to $0<\delta<\min\{1,\beta_{H}\}$ crosses the
double pole at $s=0$, whose residue is $\ln(\rho_{1}+\rho_{2})-\mathbb{E}[\ln
H]$, and yields the equivalent form
\begin{align}
\bar{\mathcal{G}}  &  =\frac{1}{2}\Biggl\{-\ln(\rho_{1}+\rho_{2}%
)+\mathbb{E}[\ln H]\nonumber\\
&  \quad+\frac{1}{2\pi j}\!\int_{\delta-j\infty}^{\delta+j\infty}\!\frac{\Gamma
(s)\Gamma(1-s)}{s}\,Q(s)\,\mathcal{T}_{H}(s)\,\,\mathrm{d}s\Biggr\},
\label{eq:mellin_rate_shift}%
\end{align}
with $\mathbb{E}[\ln H]=-\mathcal{T}_{H}^{\prime}(0)$.
\end{lemma}

\begin{IEEEproof}
Apply the Mellin--Barnes identity for $\ln(1+x)$~\cite[\S4.293.3]{GradshteynRyzhik} to each of the three shifted logarithms produced by
\eqref{eq:factorisation}, using $\mathbb{E}[(H/\rho_k)^{s}]=\rho_k^{-s}
\mathcal{T}_H(-s)$, and substitute $s\to-s$. The kernel
$\Gamma(s)\Gamma(1-s)/s=\pi/(s\sin\pi s)$ is even in $s$, so the three terms
collect into \eqref{eq:mellin_rate}; the strip $-1<\delta<0$ lies inside the
analyticity strip of $\mathcal{T}_H$, which justifies the interchange.
Crossing the double pole at $s=0$, where $\pi/(s\sin\pi s)=s^{-2}+O(1)$ and
$Q(s)\mathcal{T}_H(s)=1+s[\ln(\rho_1+\rho_2)-\mathbb{E}[\ln H]]+O(s^2)$ by
\eqref{eq:root_relations}, gives \eqref{eq:mellin_rate_shift}.
\end{IEEEproof}

The Mellin form does \emph{not} factorise over sums. The
non-identical-aperture result therefore rests on Lemma~\ref{lem:mgf}, not on
\eqref{eq:mellin_rate}. Its role here is the separation it exposes: $Q(s)$
carries only the roots, and $\mathcal{T}_{H}(s)$ only the fading statistics.
Closing the contour on either side of the strip turns that separation into
dual moment series in the single pair $Q(\pm n)$, $\mathcal{T}_{H}(\pm n)$,
\begin{align}
\bar{\mathcal{G}}  &  \sim\tfrac12\Bigl\{-\ln(\rho_{1}+\rho_{2})+\mathbb{E}%
[\ln H]\nonumber\\
&  \qquad+\sum_{n\geq1}\tfrac{(-1)^{n+1}}{n}Q(n)\mathcal{T}_{H}%
(n)\Bigr\},\label{eq:residue_series}\\
\bar{\mathcal{G}}  &  \sim\tfrac12\sum_{n\geq1}\tfrac{(-1)^{n+1}}{n}\,Q(-n)\,
\mathcal{T}_{H}(-n), \label{eq:residue_series_pos}%
\end{align}
at high and low SNR respectively. Each term is a receiver factor times a
deep-fade/diversity factor, and the term of order $n$ is available whenever
the corresponding moment is finite. The admissible orders \emph{improve} with
diversity. For a sum of $N$ independent gamma--gamma branches, with shape
parameters $\alpha,\beta$ (Section~\ref{sec:turbulence}), the threshold grows
from $n<\min(\alpha,\beta)$ to $n<N\min(\alpha,\beta)$, because $H$ can
approach zero only if all $N$ branches do so simultaneously. Both series are asymptotic and need not converge.  Note that $Q(-1)\equiv0$ and $Q(-2)\equiv-2/(\rho_{1}\rho_{2})$
exactly, by \eqref{eq:root_relations}, so, \new{for $H$ small compared with all three roots,} the low-SNR series begins at $n=2$
with leading term $\mathbb{E}[H^{2}]/(2\rho_{1}\rho_{2})$.
Section~\ref{sec:fourcorners} builds the four-corner analysis on these two series.

\subsection{Receiver-factor identities and the four corners}

\label{sec:fourcorners} The limits organise along two independent axes. The
first is the noise regime. By \eqref{eq:snr_root}, the fixed floor dominates
the denominator when $H\ll\rho_{3}$, giving $\gamma\approx H^{2}/(\rho_{1}%
\rho_{2})$, while the signal-proportional shot term dominates when $H\gg
\rho_{3}$, giving $\gamma\approx H/(\rho_{1}+\rho_{2})$; the crossover gain
$\rho_{3}$ of Section~\ref{sec:roots} separates them. The second axis is the
level of the SNR itself, $\gamma\ll1$ or $\gamma\gg1$. Crossing the two gives
four corners. Each corner is a limit in the receiver parameters with the fading distribution held \emph{fixed}; some fades may still lie on the other side of a threshold, and this does not contradict the limit.

Two exact identities, direct consequences of the root relations
\eqref{eq:root_relations}, control the low-SNR closures:
\begin{equation}
Q(-1)\equiv0,\qquad Q(-2)\equiv-\frac{2}{\rho_{1}\rho_{2}}.
\label{eq:Qidentities}%
\end{equation}
The first states that the ergodic envelope of the rational SNR has \emph{no}
first-moment term in its exact low-SNR expansion. Where the series \eqref{eq:residue_series_pos} of Lemma~\ref{lem:mellin} converges, the leading term is in $\mathbb{E}[H^{2}]$; a term in $\mathbb{E}[H]$ appears only in the shot corner, through a cancellation shown below.

\begin{proposition}
[Four-corner limits]\label{prop:corners} For the ergodic envelope
$\bar{\mathcal{G}}$ of Lemma~\ref{lem:mgf} (nats),
\begin{equation}
\bar{\mathcal{G}}\;\longrightarrow\;
\begin{cases}
\dfrac{\mathbb{E}[H^{2}]}{2\rho_{1}\rho_{2}}, & \gamma\!\downarrow
,\ \text{floor} ,\\[8pt]%
\dfrac{\mathbb{E}[H]}{2(\rho_{1}+\rho_{2})}, & \gamma\!\downarrow
,\ \text{shot} ,\\[8pt]%
\mathbb{E}[\ln H]-\tfrac12\ln(\rho_{1}\rho_{2}), & \gamma\!\uparrow
,\ \text{floor} ,\\[8pt]%
\tfrac12\mathbb{E}[\ln H]-\tfrac12\ln(\rho_{1}+\rho_{2}), & \gamma
\!\uparrow,\ \text{shot} .
\end{cases}
\label{eq:fourcorners}%
\end{equation}
Table~\ref{tab:fourcorners} lists these four limits together with their first
correction terms. \new{The floor rows are the limit $\rho_{3}\to\infty$ and the
shot rows the limit $\rho_{3}\to0$; the corrections hold within these limits.}
\end{proposition}

\begin{IEEEproof}
\emph{Floor corners.} As $\rho_3\to\infty$ (with $\rho_1\rho_2$ finite) the kernel term $e^{-\rho_3 z}$
decouples and $\bar{\mathcal{G}}\to\tfrac12\mathbb{E}[\ln(1+H^2/(\rho_1\rho_2))]$ (Lemma~\ref%
{lem:noiselim} structure). Low SNR: the positive-moment series %
\eqref{eq:residue_series_pos} applies with, by \eqref{eq:Qidentities},
vanishing $n=1$ term and leading $n=2$ term $\mathbb{E}[H^2]/(2\rho_1\rho_2)$%
. High SNR: in \eqref{eq:mellin_rate_shift} the shifted form gives $\bar{%
\mathcal{G}}\to\tfrac12\bigl[-\ln(\rho_1+\rho_2)+\mathbb{E}[\ln H]-\mathbb{E}[\ln(1+\rho_3/H)] +\sum_k%
\mathbb{E}[\ln(1+\rho_k/H)]\bigr]$ with the pair terms vanishing ($|\rho_{1,2}|=%
\sqrt{\rho_1\rho_2}\ll H$) and $\mathbb{E}[\ln(1+\rho_3/H)]\to\ln\rho_3-%
\mathbb{E}[\ln H]$ ($\rho_3\gg H$), collecting to $\tfrac12\bigl[2\mathbb{E}[\ln H]-\ln[%
(\rho_1+\rho_2)\rho_3]\bigr]=\mathbb{E}[\ln H]-\tfrac12\ln(\rho_1\rho_2)$. \emph{Shot
corners.} For $b^2\gg4aNc$ the roots are real with $\rho_1\to\rho_3$ and $%
\rho_2\to\rho_1+\rho_2$; the terms $\ln(1+H/\rho_1)$ and $\ln(1+H/\rho_3)$
cancel in \eqref{eq:factorisation}, leaving $\bar{\mathcal{G}}\to\tfrac12\mathbb{E}%
[\ln(1+H/(\rho_1+\rho_2))]$, a linear-SNR single-root average whose low- and
high-SNR residues are $\mathbb{E}[H]/(2(\rho_1+\rho_2))$ and $\tfrac12\mathbb{E}[\ln
H]-\tfrac12\ln(\rho_1+\rho_2)$.
\end{IEEEproof}

\begin{table}[t]
\caption{The four corners, in nats, with first corrections \new{within each
corner limit}, valid where the indicated moment exists.}%
\label{tab:fourcorners}%
\centering
\renewcommand{\arraystretch}{1.3} \setlength{\tabcolsep}{3pt}
\begin{tabular}
[c]{|c|c|c|}\hline
Regime & Leading term & First correction\\\hline
Low-SNR, floor & $\dfrac{\mathbb{E}[H^{2}]}{2\rho_{1}\rho_{2}}$ &
$-\dfrac{\mathbb{E}[H^{4}]}{4(\rho_{1}\rho_{2})^{2}}$\\\hline
Low-SNR, shot & $\dfrac{\mathbb{E}[H]}{2(\rho_{1}+\rho_{2})}$ & $-\dfrac
{\mathbb{E}[H^{2}]}{4(\rho_{1}+\rho_{2})^{2}}$\\\hline
High-SNR, floor & $\mathbb{E}[\ln H]-\tfrac12\ln(\rho_{1}\rho_{2})$ &
$+\dfrac{\rho_{1}\rho_{2}\,\mathbb{E}[H^{-2}]}{2}$\\\hline
High-SNR, shot & $\tfrac12\mathbb{E}[\ln H]-\tfrac12\ln(\rho_{1}+\rho_{2})$ &
$+\dfrac{(\rho_{1}+\rho_{2})\,\mathbb{E}[H^{-1}]}{2}$\\\hline
\end{tabular}
\end{table}

Proposition~\ref{prop:corners} gives two effects of the signal-dependent APD noise. At \emph{low} SNR it switches the governing fading
statistic from $\mathbb{E}[H^{2}]$ to $\mathbb{E}[H]$: the floor-limited
receiver rewards intensity fluctuation, through $\mathbb{E}[H^{2}%
]=\mathbb{E}[H]^{2}+\mathrm{Var}\,H$, while the shot-limited receiver is
indifferent to it \emph{to first order} (higher-order corrections still depend
on higher moments). At \emph{high} SNR it \emph{halves} the coefficient
multiplying $\mathbb{E}[\ln H]$ in the leading envelope, from unity to
$\tfrac12$. The reason is that the shot-noise variance grows with the signal, so each tenfold increase of the gain \new{adds} half the rate that it \new{adds} with a fixed noise floor. The change between the two regimes happens near $H=\rho_{3}$, so comparing $H$ with $\rho_{3}$ tells whether a link is floor-limited or shot-limited. The corners describe the
envelope $\mathcal{G}$, on which Theorem~\ref{thm:sandwich} places an all-SNR
bracket. This bracket does not in general transfer the leading low-SNR
coefficient to $I$ itself, since the lower edge is clipped at zero there.

\begin{newpart}
At high SNR it does, because the width of the bracket stays bounded, by
\eqref{eq:Jcap}. With $M$ fixed and
$\bar n\to\infty$, $\rho_{1}+\rho_{2}=F/(v\bar n)\to0$ and $\rho_{3}\to0$
with $\rho_{3}/(\rho_{1}+\rho_{2})$ fixed. The high-SNR shot corner still
applies: $\bar{\mathcal{G}}_{X}-\frac12\mathbb{E}[\ln(H/(\rho_{1}+\rho_{2}))]
=\frac12\mathbb{E}[\ln((\rho_{1}+\rho_{2})/H+H/(H+\rho_{3}))]\to0$ by
dominated convergence \new{(bound $C+|\ln H|$)} when $\mathbb{E}|\ln H|<\infty$. Hence
\begin{equation}
\bar{\mathcal{G}}_{X}=\tfrac12\ln\bar n+\tfrac12\mathbb{E}[\ln H]
+\tfrac12\ln(v/F)+o(1),
\label{eq:highsnr_slope}%
\end{equation}
and $\mathbb{E}[I(H)]=\tfrac12\ln\bar n+O(1)$. The ergodic mutual information grows as $\frac12\ln\bar n$, the fading
counterpart of the pre-log $\frac12$ of~\cite{Moser2012}, and diversity enters $\bar{\mathcal{G}}_{X}$ only through $\frac12\mathbb{E}[\ln H]$.
\end{newpart}

\subsection{Fading and diversity factors}

\label{sec:fadingfactors} The channel enters \eqref{eq:fourcorners} through
three functionals, each available in closed or single-integral form for
arbitrary, possibly non-identical apertures. With unit-mean branches,
$\mathbb{E}[H]=N$ and\new{, for independent branches,}
\begin{equation}
\mathbb{E}[H^{2}]=N^{2}+\sum_{i=1}^{N}\sigma_{I,i}^{2} \label{eq:EH2}%
\end{equation}
with $\sigma_{I,i}^{2}$ the per-branch scintillation index
(Section~\ref{sec:turbulence}); identical branches give $\mathbb{E}%
[H^{2}]=N^{2}+N\sigma_{I}^{2}$. The log-moment $\mathbb{E}[\ln H]$ is likewise
available \new{as a single integral}, by the same device used for $\mathbb{E}[\new{J_{X}}(H)]$ and
$\mathbb{E}[\ln\new{(v\gamma(H))}]$ in Section~\ref{sec:mgf-lemma}. Diversity thus acts through $\mathbb{E}[H^{2}]/N=N+\sigma_{I}^{2}$ in the low-floor corner (identical branches; the floor $Nc$ also grows with $N$), through $\mathbb{E}[H]=N$ in the low-shot corner, and through $\mathbb{E}[\ln H]$ in both high corners. By Jensen's
inequality (concavity of $\ln$), $\mathbb{E}[\ln H]\le\ln\mathbb{E}[H]=\ln N$
always; for identical, independent branches \new{under mild moment conditions},
channel hardening sharpens this to
\begin{equation}
\mathbb{E}[\ln H]=\ln N-\frac{\mathrm{Var}(H)}{2N^{2}}+O(N^{-2}),
\label{eq:Elnhard}%
\end{equation}
so $\mathbb{E}[\ln H]$ approaches $\ln N$ \emph{from
below} as $N$ grows and per-branch fluctuations average out.

\section{Design and Numerical Results}

\label{sec:design} This section converts the root-level analysis into design statements and
reports the ergodic envelope in bits, $\bar{\mathcal{G}}/\ln2$. By
\new{\eqref{eq:ergo_combined}}, $\bar{\mathcal{R}}_{L}/\ln2$ (with $\bar{\mathcal{R}}_{L}=\max\{0,\bar{\mathcal{G}}-D,\bar{\mathcal{F}}-D\}$ in nats, $D=0.4189$~nats $=0.604$~bits) is a proven lower bound on the ergodic mutual information, in bits, and adding $\mathbb{E}[J]$ of \new{\eqref{eq:EJ}} to $\bar{\mathcal{G}}$ gives a proven upper bound. So every envelope curve has proven bounds on both sides. \new{All curves use adaptive quadrature of \eqref{eq:mgf_reg} (Section~\ref{sec:quadrature}),} with the branch MGFs from \eqref{eq:ggmgf} \new{or \eqref{eq:lognormalmgf}; Table~\ref{tab:sens} uses $4\times10^{6}$ shared fades}. \new{Monte Carlo simulation over the fading samples,
shown as markers, checks the curves in every figure.} Unless stated
otherwise: $N=4$ i.i.d.\ gamma--gamma apertures with $(\alpha,\beta)=(4,2.5)$,
ionisation ratio $k_{A}=0.7$, background count $K_{b}=50 $, and thermal power
$\sigma_{\mathrm{th}}^{2}=10^{4}$. \new{We also use $\alpha=\beta=0.4317$ ($\sigma_{I}^{2}=10$) and call it extreme turbulence; its scintillation index is far above the values near one that the gamma--gamma model describes for real links~\cite{Andrews}.}

\subsection{Numerical evaluation}

\label{sec:quadrature} We \new{also} evaluated the folded integral \eqref{eq:mgf_reg} by
Gauss--Laguerre quadrature, whose weight the folded integrand carries
explicitly, and verified it against \new{the} adaptive integration \new{used for the
curves} and Monte Carlo simulation. \new{Its accuracy depends on the scaling of $z$ and on the regime: when the floor dominates, the integrand oscillates on the scale $\sqrt{\rho_{1}\rho_{2}}$ (cf.\ Lemma~\ref{lem:noiselim}), and in the deep shot-limited case the term $e^{-\rho_{3}z}$ decays too slowly for the Laguerre weight. So all curves use adaptive quadrature, with relative tolerance $10^{-10}$; the simulated envelope with $\widehat{M}$ in Table~\ref{tab:sens} agrees with it to $3\times10^{-4}$~bits, and to $2\times10^{-3}$~bits in extreme turbulence.} For complex-conjugate roots the kernel is formed in real
arithmetic as $2e^{-\mu z}\cos(\omega z)$, avoiding the cancellation a
complex-exponential implementation would incur.

\begin{newpart}
\subsection{Ergodic bounds under fading}

\label{sec:ergodic_mc}
\begin{figure}[t]
\centering
\begin{tikzpicture}
\begin{semilogxaxis}[fso,width=0.98\columnwidth,height=5.5cm,
  xlabel={mean signal count $\bar n$},
  ylabel={bits/channel use},
  title={gamma--gamma, $\alpha{=}4$, $\beta{=}2.5$},
  xmin=1,xmax=1e4,ymin=-0.5,ymax=6.3,
  legend style={at={(0.02,0.98)},anchor=north west,legend columns=1},
]
\addplot[name path=lo,draw=none,forget plot] table[x=nbar,y=lo]{ergodic_mod.dat};
\addplot[name path=up,draw=none,forget plot] table[x=nbar,y=up]{ergodic_mod.dat};
\addplot[blue!10,forget plot] fill between[of=lo and up];
\addplot[thick,blue,densely dotted] table[x=nbar,y=up]{ergodic_mod.dat};
\addplot[thick,black,dashed] table[x=nbar,y=GmD]{ergodic_mod.dat};
\addplot[thick,red!80!black,dashdotted] table[x=nbar,y=FmD]{ergodic_mod.dat};
\addplot[fso sim,black] table[x=nbar,y=I]{ergodic_mod_mc.dat};
\legend{$\bar{\mathcal{G}}+\mathbb{E}[J]$\text{, }\eqref{eq:mgf_rate}+\eqref{eq:EJ},$\bar{\mathcal{G}}-D$\text{, }\eqref{eq:mgf_rate},
        $\bar{\mathcal{F}}-D$\text{, }\eqref{eq:Frate},$\mathbb{E}[I(H)]$ (simulation)}
\end{semilogxaxis}
\end{tikzpicture}
\caption{Ergodic bounds of Theorem~\ref{thm:sandwich} and
Proposition~\ref{prop:idea1} against $\bar n$, default parameters, $M=20$.
The band runs from
$\max\{0,\bar{\mathcal{G}}-D,\bar{\mathcal{F}}-D\}$ to
$\bar{\mathcal{G}}+\mathbb{E}[J]$; $\mathbb{E}[I(H)]$ is simulated from \eqref{eq:IH}, with $p(y\,|\,H)$ by quadrature ($2\times10^{5}$ draws per point).}%
\label{fig:ergodic_mc}%
\end{figure}
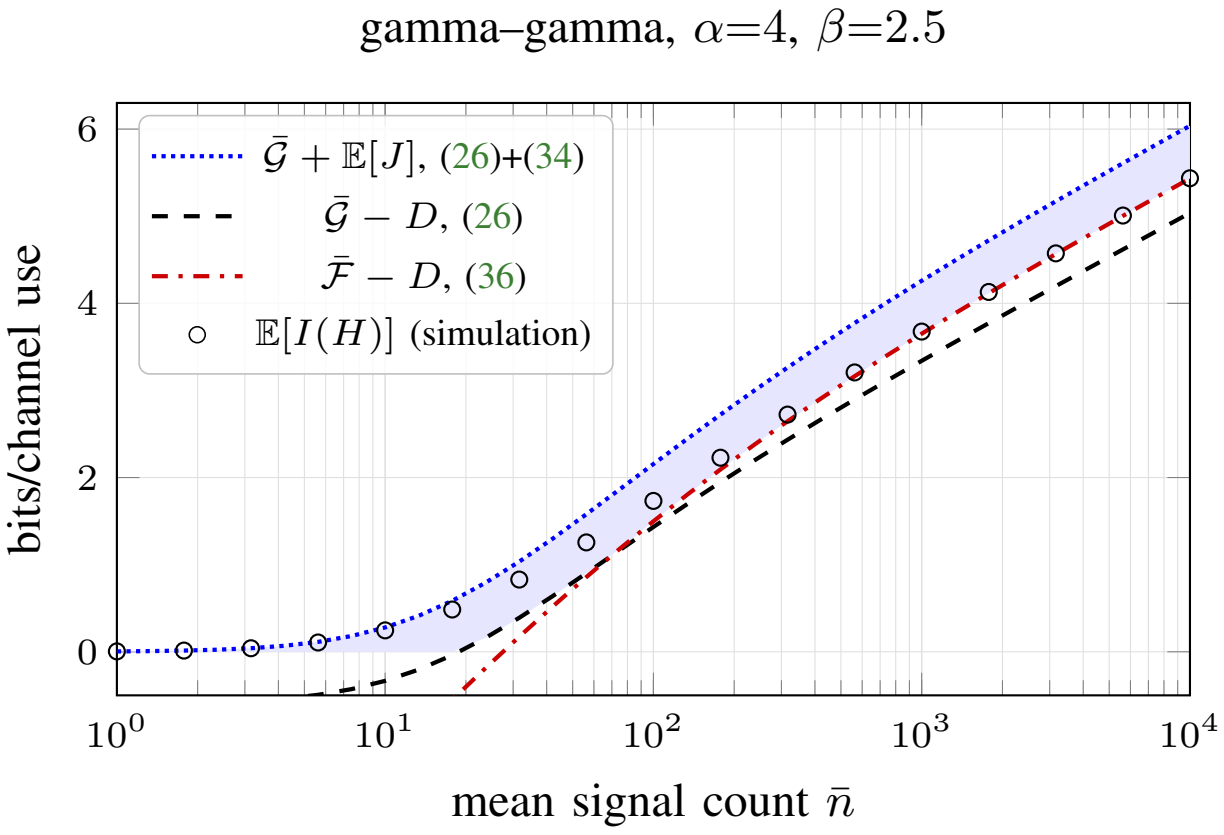
Fig.~\ref{fig:ergodic_mc} checks the bounds after averaging over the fading.
We plot them and the ergodic mutual information $\mathbb{E}[I(H)]$, simulated
with $I(H)$ from \eqref{eq:IH}, against $\bar n$. We observe that $\mathbb{E}[I(H)]$ lies inside the band \new{(within the simulation error)},
following the upper edge at low $\bar n$ and the lower edge at high $\bar n$,
and that the width tends to a constant. At low $\bar n$ the link is floor-limited, so
\new{$J$ of \eqref{eq:Jdef} is small compared with $\bar{\mathcal{G}}$ at these parameters,} and $\mathbb{E}[I(H)]\approx\bar{\mathcal{G}}$. At high $\bar n$, $\mathbb{E}[I(H)]$ approaches the lower edge of Proposition~\ref{prop:idea1}, as expected from Fig.~\ref{fig:photonaxis}, and the width tends to $D$; for every fading law it stays
below $D+\gamma_{\mathrm{E}}/2$\new{, by \eqref{eq:Jcap}}.
\end{newpart}

\subsection{Optimal avalanche gain and the mean-channel rule}

\label{sec:mstar} 
\begin{figure}[t]
\centering
\begin{tikzpicture}
\begin{semilogxaxis}[fso,width=0.98\columnwidth,height=5cm,
  xlabel={mean signal count $\bar n$},
  ylabel={$\bar{\mathcal{G}}/\ln 2$ (bits)},
  title={gamma--gamma, extreme turbulence ($\sigma_I^2{=}10$)},
  legend style={at={(0.02,0.98)},anchor=north west},
  xmin=10,xmax=1e4,ymin=0,ymax=6.5,
  ]
\addplot[thick,black,dash dot] table[x=nbar,y=M1]{mopt_gg.dat};
\addplot[thick,blue,dotted] table[x=nbar,y=M10]{mopt_gg.dat};
\addplot[thick,violet,dashed] table[x=nbar,y=M50]{mopt_gg.dat};
\addplot[thick,red,,dash dot] table[x=nbar,y=M100]{mopt_gg.dat};
\addplot[thick,orange] table[x=nbar,y=Mhat]{mopt_gg.dat};
\addplot[fso sim,black,forget plot] table[x=nbar,y=M1]{mopt_gg_mc.dat};
\addplot[fso sim,blue,forget plot] table[x=nbar,y=M10]{mopt_gg_mc.dat};
\addplot[fso sim,violet,forget plot] table[x=nbar,y=M50]{mopt_gg_mc.dat};
\addplot[fso sim,red,forget plot] table[x=nbar,y=M100]{mopt_gg_mc.dat};
\addplot[fso sim,orange,forget plot] table[x=nbar,y=Mhat]{mopt_gg_mc.dat};
\addlegendimage{fso sim,black}
\legend{$M{=}1$,$M{=}10$,$M{=}50$,$M{=}100$,$\widehat M$,simulation}
\end{semilogxaxis}
\end{tikzpicture}\caption{Ergodic envelope against $\bar n$ for
fixed gains $M\in\{1,10,50,100\}$ and the closed-form $\protect\widehat{M}$
\eqref{eq:Mhat}; gamma--gamma fading with $\sigma_{I}^{2}=10$, $N{=}4$,
$k_{A}{=}0.7$, $K_{b}{=}50$, $\sigma_{\mathrm{th}}^{2}{=}10^{4}$. \new{Circles: Monte
Carlo, $10^{6}$ fades per point.}}%
\label{fig:mopt}%
\end{figure}
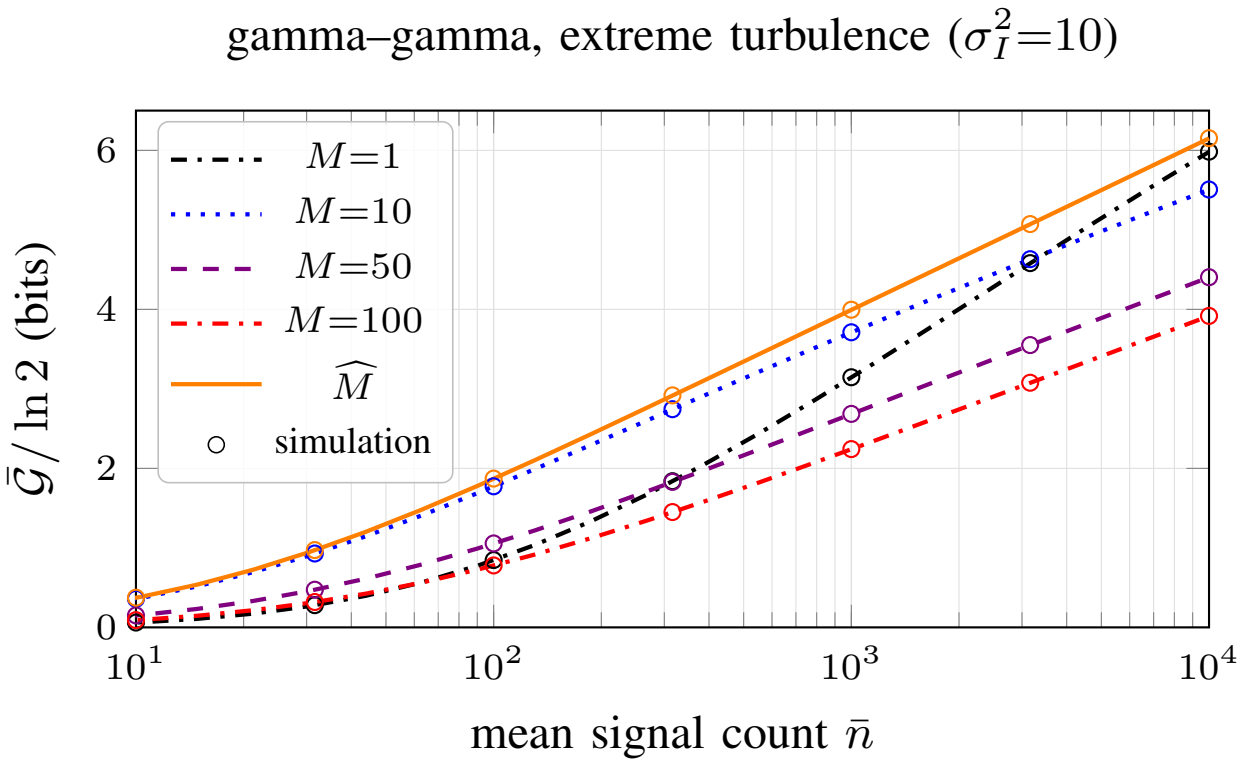

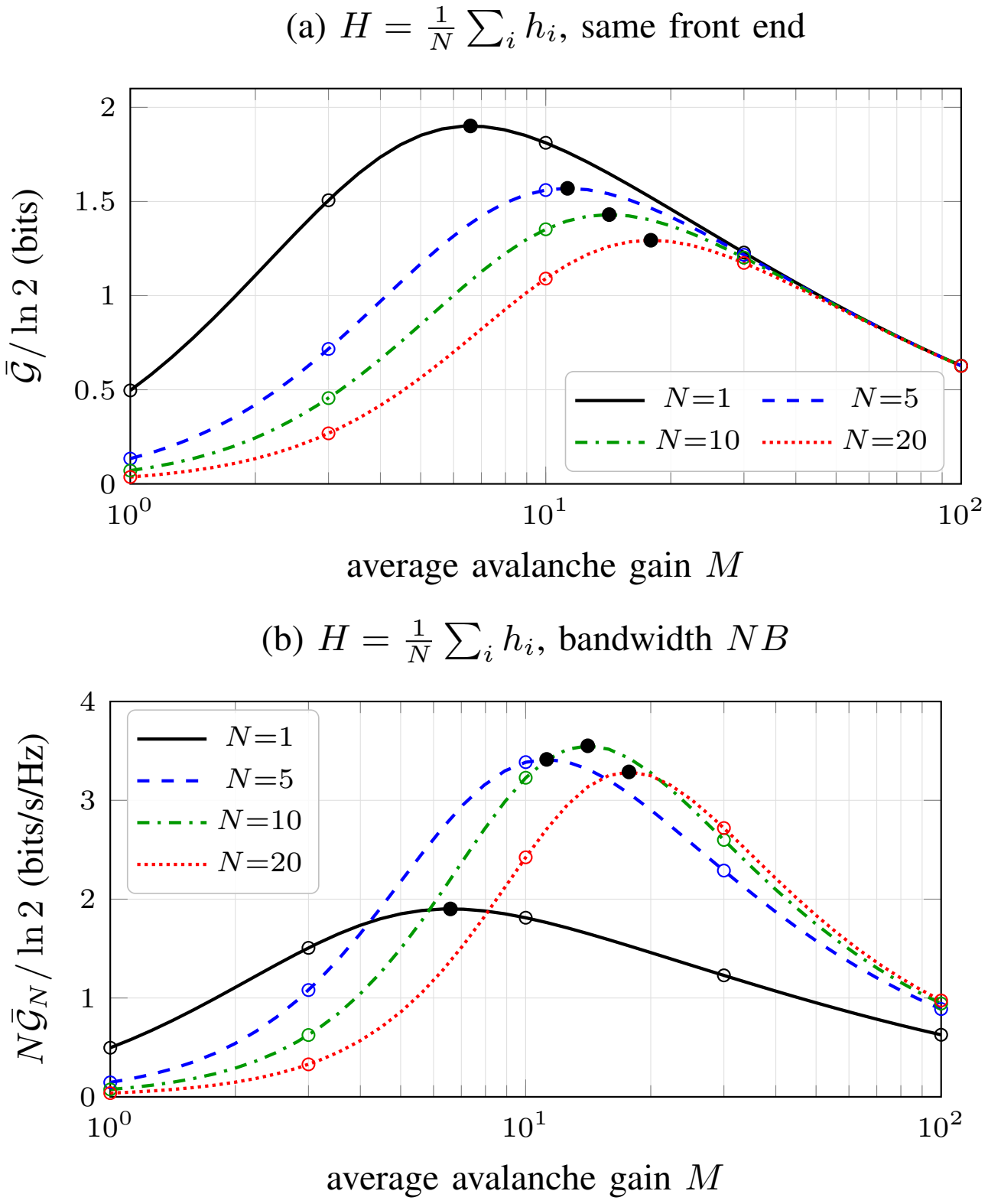
\begin{figure}[t]
\centering
\ifmarkup\color{blue}\fi
\begin{tikzpicture}
\begin{semilogxaxis}[fso,width=0.99\linewidth,height=5cm,
  xlabel={average avalanche gain $M$},
  ylabel={$\bar{\mathcal{G}}/\ln 2$ (bits)},
  title={(a) $H=\frac1N\sum_i h_i$, same front end},
  xmin=1,xmax=100,ymin=0,ymax=2.1,ytick={0,0.5,1,1.5,2},
  legend style={at={(0.98,0.03)},anchor=south east,
    legend columns=2,/tikz/every even column/.append style={column sep=3pt}}]
\addplot[fso N1]                table[x=M,y=D1]  {rate_vs_M.dat};
\addplot[fso N5]          table[x=M,y=D5]  {rate_vs_M.dat};
\addplot[fso N10] table[x=M,y=D10] {rate_vs_M.dat};
\addplot[fso N20]   table[x=M,y=D20] {rate_vs_M.dat};
\addplot[fso sim,black,forget plot]        table[x=M,y=D1]  {rate_vs_M_mc.dat};
\addplot[fso sim,blue,forget plot]         table[x=M,y=D5]  {rate_vs_M_mc.dat};
\addplot[fso sim,black!40!green,forget plot] table[x=M,y=D10] {rate_vs_M_mc.dat};
\addplot[fso sim,red,forget plot]          table[x=M,y=D20] {rate_vs_M_mc.dat};
\addplot[fso opt,black,forget plot] table[x=Mopt,y=Gopt]{rate_vs_M_opt.dat};
\legend{$N{=}1$,$N{=}5$,$N{=}10$,$N{=}20$}
\end{semilogxaxis}
\end{tikzpicture}\\[2pt]
\begin{tikzpicture}
\begin{semilogxaxis}[fso,width=0.99\linewidth,height=5cm,
  xlabel={average avalanche gain $M$},
  ylabel={$N\bar{\mathcal{G}}_N/\ln 2$ (bits/s/Hz)},
  title={(b) $H=\frac1N\sum_i h_i$, bandwidth $NB$},
  xmin=1,xmax=100,ymin=0,ymax=4,ytick={0,1,2,3,4},
  legend style={at={(0.02,0.98)},anchor=north west,
    legend columns=1}]
\addplot[fso N1]                     table[x=M,y=D1]  {thru_vs_M.dat};
\addplot[fso N5]               table[x=M,y=D5]  {thru_vs_M.dat};
\addplot[fso N10] table[x=M,y=D10] {thru_vs_M.dat};
\addplot[fso N20]        table[x=M,y=D20] {thru_vs_M.dat};
\addplot[fso sim,black,forget plot]          table[x=M,y=D1]  {thru_vs_M_mc.dat};
\addplot[fso sim,blue,forget plot]           table[x=M,y=D5]  {thru_vs_M_mc.dat};
\addplot[fso sim,black!40!green,forget plot] table[x=M,y=D10] {thru_vs_M_mc.dat};
\addplot[fso sim,red,forget plot]            table[x=M,y=D20] {thru_vs_M_mc.dat};
\addplot[fso opt,black,forget plot] table[x=Mopt,y=Topt]{thru_vs_M_opt.dat};
\legend{$N{=}1$,$N{=}5$,$N{=}10$,$N{=}20$}
\end{semilogxaxis}
\end{tikzpicture}
\caption{One aperture tiled by $N$ detectors: (a) ergodic envelope against
$M$, same front end; (b) rate $N\bar{\mathcal{G}}_{N}/\ln2$, normalised by
$B$, each detector at its RC bandwidth $NB$. Dots: best $M$; circles:
Monte Carlo ($10^{6}$ fades). $K_{b}{=}1$, $\bar n{=}100$ at $B$, other
parameters as in Section~\ref{sec:design}.}%
\label{fig:apertures}%
\end{figure}

On the photon-counting path ($a=\bar n^{2}$, $b=F(M)\bar n$,
$c(M)=F(M)K_{b}+\sigma_{\mathrm{th}}^{2}/M^{2}$; we keep the $M$-dependence
explicit here because the optimisation acts on both) the root combinations of Section~\ref{sec:roots} scale as $\rho_{1}+\rho_{2}=F(M)/\bar{n}$, $\rho
_{1}\rho_{2}=Nc(M)/\bar{n}^{2}$ and $\rho_{3}=Nc(M)/(F(M)\bar{n})$. $M$ acts on the first two in opposite ways: a larger $M$ increases $F(M)$ but reduces the thermal part of $c(M)$, so there is a best $M$ between the extremes.
We \new{observe that} the exact ergodic \new{envelope is unimodal in $M$}, with a broad interior maximum \new{(Figs.~\ref{fig:apertures}(a)
and~\ref{fig:mrc}(b)), and that the best fixed gain moves to a smaller $M$ as
the count grows (Fig.~\ref{fig:mopt})}. More signal photons mean
less need for avalanche multiplication. A simple rule does not need the ergodic average: choose the gain that maximises the SNR at the \emph{mean channel} $H=\mathbb{E}[H]=N$, that is, minimise $F(M)(\bar{n}+K_{b})+\sigma_{\mathrm{th}}^{2}/M^{2}$. Setting the derivative to zero
gives $k_{A}(\bar{n}+K_{b})M^{3}+(1-k_{A})(\bar{n}+K_{b})M=2\sigma
_{\mathrm{th}}^{2}$, whose left side increases strictly in $M>0$: the
mean-channel optimum is the unique positive root of a cubic\new{, clipped at one}. Using $F^{\prime
}(M)=k_{A}+(1-k_{A})M^{-2}\simeq k_{A}$, accurate once $M^{2}\gg
(1-k_{A})/k_{A}$, drops the linear term and gives the closed form
\begin{equation}
\widehat{M}=\max\biggl\{1,\biggl(\frac{2\sigma_{\mathrm{th}}^{2}}{k_{A}%
\,(\bar{n}+K_{b})}\biggr)^{\!1/3}\biggr\}. \label{eq:Mhat}%
\end{equation}
\new{This is the classical SNR-optimal avalanche
gain~\cite{Personick1971,GagliardiKarp}, here at the mean channel; we observe in Table~\ref{tab:sens}
that this fade-free choice nearly maximises the ergodic envelope.}
Equation~\eqref{eq:fourcorners} suggests why: $M$ enters each corner only through $\rho_{1}+\rho_{2}$ and $\rho_{1}\rho_{2}$, which do not depend on the fade, so fading changes the weight of each corner but hardly moves the best $M$.

\begin{newpart}
\begin{table}[t]
\caption{Ergodic envelope with $\protect\widehat{M}$ of \eqref{eq:Mhat}, and
loss of $M^{\star}(H)$ and of $\protect\widehat{M}$ against exact per-fade
optimisation, in bits ($4\times10^{6}$ shared fades).}%
\label{tab:sens}%
\centering
{\footnotesize\setlength{\tabcolsep}{4pt}
\begin{tabular}[c]{l|cccc}\hline
& $\bar n=10$ & $10^{2}$ & $10^{3}$ & $10^{4}$\\\hline
$\bar{\mathcal{G}}(\widehat{M})/\ln2$ & $0.4079$ & $2.5781$ & $4.9109$ & $7.0893$\\
loss of $M^{\star}(H)$ & $0.0000$ & $0.0000$ & $0.0002$ & $0.0031$\\\hline
\multicolumn{5}{l}{loss of $\widehat{M}$, with one parameter changed:}\\
none & $0.0002$ & $0.0053$ & $0.0123$ & $0.0156$\\
gamma--gamma $(2.06,1.34)$ & $0.0004$ & $0.0098$ & $0.0263$ & $0.0308$\\
extreme turbulence $\sigma_{I}^{2}=10$ & $0.0018$ & $0.0226$ & $0.1189$ & $0.1844$\\
log-normal, $\sigma_{I}^{2}=0.5$ & $0.0001$ & $0.0035$ & $0.0075$ & $0.0105$\\
$k_{A}=0.2$ & $0.0002$ & $0.0039$ & $0.0085$ & $0.0313$\\

$K_{b}=5$ & $0.0033$ & $0.0124$ & $0.0139$ & $0.0158$\\
$K_{b}=500$ & $0.0000$ & $0.0004$ & $0.0055$ & $0.0144$\\
$\sigma_{\mathrm{th}}^{2}=10^{3}$ & $0.0003$ & $0.0053$ & $0.0144$ & $0.0000$\\
\hline
\end{tabular}}
\end{table}
\new{Table~\ref{tab:sens} checks this.} Close gain \emph{values} do not prove a small rate loss, so \new{Table~\ref{tab:sens} gives the loss of} the ergodic envelope \new{against exact per-fade optimisation for two rules. The first is the} \emph{adaptive} cube-root rule
\begin{equation}
M^{\star}(H)=\max\biggl\{1,\biggl(\frac{2N\sigma_{\mathrm{th}}^{2}}{k_{A}\,(\bar nH+NK_{b})}\biggr)^{\!1/3}\biggr\},
\label{eq:Mstar}%
\end{equation}
which \new{is} \eqref{eq:Mhat} with $H$ in place of its mean $N$. The second is the \emph{fixed} rule $\widehat{M}$, which uses no fade information\new{. The table starts from the default parameters and changes the turbulence, $k_{A}$, the background and the thermal floor one at a time. We observe that, \new{by default,} $M^{\star}(H)$ loses almost nothing,
that $\widehat{M}$ loses a small fraction of the envelope in every row except
extreme turbulence at high $\bar n$, and that the loss grows with $\bar n$ except
where $\widehat{M}$ is clipped at one. The form of $M^{\star}(H)$ explains
this: it depends on the fade only through $\bar nH+NK_{b}$. When $NK_{b}$
dominates, one fixed gain is almost optimal; when $\bar nH$ dominates,
$M^{\star}(H)\propto H^{-1/3}$ follows the fade, and the loss grows with the
spread of $\ln H$, large in extreme turbulence. At high $\bar n$,
$\widehat{M}$ approaches one and $F^{\prime}(M)\simeq k_{A}$ is less accurate,
more so for a small $k_{A}$.} The comparison is between envelopes; we have not separately
optimised the mutual information itself. \new{Error-rate studies of APD links also find an optimal gain that hardly changes with the turbulence and grows with the receiver temperature~\cite{cvijetic2008bounds,Luong2013,Chang2022apd}. There it depends little on the signal level~\cite{Gu2020apd,Chang2022apd}, but here it does: the average error rate is set by deep fades, where $\bar nH\ll NK_{b}$ and \eqref{eq:Mstar} does not depend on $\bar n$, while the ergodic rate is set by typical fades.}
\end{newpart}

Fig.~\ref{fig:mopt} shows the resulting ergodic envelope across the count
sweep for four fixed gains ($M=1,10,50,100$) and the closed-form $\widehat{M}%
$, under gamma--gamma fading \new{in extreme turbulence} ($\sigma_{I}^{2}=10$). No fixed $M$ is best over the whole range: as $\bar n$ grows, the link moves from floor-limited to shot-limited, the excess noise $F(M)$ costs more, and each large fixed gain falls below a smaller one. $\widehat{M}$ lies above all four fixed-gain curves over the whole range and needs no fade information.

\begin{newpart}
Fig.~\ref{fig:apertures} asks whether one large detector or $N$ small ones with
EGC should fill one aperture. The aperture covers $20$ independent patches of
the irradiance and is tiled by $N=1,5,10,20$ detectors. Every tiling collects
the same light: detector $i$ covers $1/N$ of the area and sees $h_{i}/N$,
where the unit-mean $h_{i}$ averages the patches it covers. So all receivers see the same gain $H=\frac1N\sum_{i}h_{i}$ \new{(in this example only)}, with $\mathbb{E}[H]=1$, and each
detector collects $K_{b}/N$ of the background. In panel~(a) all detectors have the same front end, so only the number of front ends changes, and the floor
$Nc$ of \eqref{eq:geff3}, with $K_{b}/N$ in place of $K_{b}$, is
\begin{equation}
c_{N}(M)=F(M)K_{b}+N\sigma_{\mathrm{th}}^{2}/M^{2}. \label{eq:cN}
\end{equation}
We plot the ergodic envelope against $M$ for the four values of $N$. We
observe that one detector is above the arrays at every $M$, that the gap
closes as $M$ grows, and that the best $M$ (dots) grows with $N$. Since
$\gamma=aH^{2}/(bH+c_{N})$ falls with $c_{N}$, one detector is never worse at
the same $M$. At small $M$ the thermal part of \eqref{eq:cN} dominates, so by
the floor corner of \eqref{eq:fourcorners} the envelope falls roughly as $1/N$.
Avalanche gain divides the thermal part by $M^{2}$, so the gap closes: the
mean-channel rule with \eqref{eq:cN} gives $\widehat{M}_{N}=N^{1/3}\widehat{M}$,
at which the total noise grows only as $N^{1/3}$. Avalanche gain thus turns
the cost $N$ of the extra front ends into about $N^{1/3}$.

Panel~(a) runs every detector at the same bandwidth $B$, the bandwidth of the
large detector. But the bandwidth of an RC-limited photodetector is inversely
proportional to its area~\cite[Eq.~(6)]{Bashir2024}: the junction capacitance
$C$ grows with the area, and the bandwidth is $B=1/(2\pi RC)$. So, with the
same load $R$, a detector with $1/N$ of the area has the bandwidth $NB$. At this bandwidth the array sends $NB$ symbols per second, $N$
times as many as one detector, and each symbol holds $1/N$ of the signal and
background counts. The thermal count variance of a detector scales as
$1/(RB)$~\cite[Sec.~4.2]{GagliardiKarp}, so each small detector has
$\sigma_{\mathrm{th}}^{2}/N$, and the $N$ detectors together keep the floor
$\sigma_{\mathrm{th}}^{2}$. The SNR per symbol of the combined output is then
\begin{equation}
\gamma_{N}(H)=\frac{(\bar nH/N)^{2}}{F\bar nH/N+FK_{b}/N+\sigma_{\mathrm{th}}^{2}/M^{2}}.
\label{eq:gN}
\end{equation}
With $\bar{\mathcal{G}}_{N}$ the average of $\mathcal{G}$ for \eqref{eq:gN},
the rate of the array is $NB\bar{\mathcal{G}}_{N}$, against
$B\bar{\mathcal{G}}_{1}$ for one detector. In panel~(b) we plot this rate
divided by $B$, $N\bar{\mathcal{G}}_{N}/\ln2$ in bits/s/Hz, against $M$. We observe that, without avalanche gain, the arrays are worse than one detector. With the best gain, every array here gives $1.7$ to $1.9$ times the envelope throughput of one detector.

The noise regime explains why the arrays are worse than one detector without
avalanche gain and better with it. Per fade, the array gains when
$N\ln(1+\gamma_{N})>\ln(1+\gamma_{1})$. Without avalanche gain the link is
thermal-limited, $\gamma_{N}\approx\gamma_{1}/N^{2}$, and the array pays only
above an SNR that grows with $N$. This is the regime of Bashir
\emph{et al.}~\cite{Bashir2024}, who study receivers without avalanche gain
and find a best detector area that balances the collected power against the
bandwidth. Avalanche gain divides the thermal floor by $M^{2}$ and moves the
link towards the shot-limited case, $\gamma_{N}\approx\gamma_{1}/N$, where
$N\ln(1+\gamma_{1}/N)$ grows with $N$ for every $\gamma_{1}$. A simulation of the mutual information at the best $M$
($4\times10^{5}$ channel draws per point) gives $1.8$, $2.1$ and $2.6$ times
the rate of one detector for $N=5,10,20$, more than the envelope ratios. At the best $M$ the split link is shot-limited, so $J$ of \eqref{eq:Jdef} is not small compared with $\mathcal{G}$ at the low SNR of a symbol with few counts, and $I(H)$ moves towards the upper edge; for one detector it lies below $\mathcal{G}$. This assumes RC-limited detectors~\cite[Eq.~(8)]{Bashir2024} and a gain--bandwidth product that allows $M$ at the higher rate; at $N=20$ a symbol holds only $5$ photons, where the Gaussian model of Section~\ref{sec:sdg-model} is least accurate.

Fig.~\ref{fig:mrc} shows what MRC adds to EGC, and how close the two edges of
Proposition~\ref{prop:mrc} are. In panel~(a) we plot the ergodic envelope of MRC, by
simulation, and the two edges of \eqref{eq:mrc_bracket}, by
Lemma~\ref{lem:mgf}, against $\bar n$ for $N=4$ and $20$. We observe three things. The MRC markers lie between the edges and close to the EGC edge. The bracket is wider for $N=20$, and there MRC lies further below the upper edge. The gap between the edges first grows with $\bar n$ and then closes. The
theory explains this. The two edges differ only in the floor, $Nc$ or $c$. At
low $\bar n$, $bh_{i}\ll c$ and $\frac12\ln(1+\gamma)\approx\gamma/2$, so by
\eqref{eq:Gamma_mrc} and \eqref{eq:mrc_bracket} the edges differ by the factor
$N$. For i.i.d.\ branches, \eqref{eq:EH2} shows that MRC exceeds EGC only by
the factor $N(1+\sigma_{I}^{2})/(N+\sigma_{I}^{2})<1+\sigma_{I}^{2}$,
whatever $N$. So MRC stays near the lower edge, and the upper edge moves away
from it as $N$ grows. At low $\bar n$ all three are small. At high $\bar n$
the link becomes shot-noise limited, the floor no longer matters, and the SNR
in both edges tends to $aH/b$. So the gap opens only at moderate $\bar n$, and
there MRC gains most over EGC. Panel~(b) plots the same quantities against $M$
at $\bar n=100$. We observe that MRC is clearly above EGC only at small $M$,
that it lies almost on the EGC curve near and beyond the best gain, and that
MRC and EGC are best at about the same $M$. Avalanche gain divides the thermal
part of the floor $c(M)=F(M)K_{b}+\sigma_{\mathrm{th}}^{2}/M^{2}$ by $M^{2}$,
so it does part of what MRC does: it lifts the link off the floor. With $M$
near $\widehat{M}$, MRC therefore adds little over EGC, and the gain rule
\eqref{eq:Mhat} also serves MRC.
\end{newpart}

\begin{figure}[t]
\centering
\begin{tikzpicture}
\begin{axis}[fso,name=main,
xmode=log, 
width=0.98\columnwidth,height=5cm,
  xlabel={normalised thermal noise $\eta_{\mathrm{th}}=\sigma_{\mathrm{th}}^2/\bar n^2$},
  ylabel={$\bar{\mathcal{G}}(\widehat M)/\bar{\mathcal{G}}(1)$},
    legend style={at={(0.02,0.98)},anchor=north west,legend columns=2},
xmin=10^-1, xmax=10^3,
  ymin=1,ymax=14]
\addplot[fso N1]              table[x=x1,y=r1]{gainbenefit_gg.dat};
\addplot[fso N5]        table[x=x5,y=r5]{gainbenefit_gg.dat};
\addplot[fso N20] table[x=x20,y=r20]{gainbenefit_gg.dat};
\addplot[fso sim,black,forget plot] table[x=eta,y=r1]{gainbenefit_gg_mc3.dat};
\addplot[fso sim,blue,forget plot]  table[x=eta,y=r5]{gainbenefit_gg_mc3.dat};
\addplot[fso sim,red,forget plot]   table[x=eta,y=r20]{gainbenefit_gg_mc3.dat};
\addlegendimage{fso sim,gray}
\legend{$N{=}1$,$N{=}5$,$N{=}20$,simulation}
\addplot[fso ref,gray,forget plot] coordinates {(0.1,1.3) (10,1.3) (10,3.6) (0.1,3.6) (0.1,1.3)};
\coordinate (insetpos) at (rel axis cs:0.03,0.26);
\end{axis}
\begin{axis}[fso,xmode=log,
  at={(insetpos)},anchor=outer south west,
  width=0.52\columnwidth,height=2.55cm,
  xmin=0.1,xmax=10,ymin=1.3,ymax=3.6,
  ytick={2,3},
  tick label style={font=\tiny},
  axis line style={draw=black!30},
  every tick/.style={black!30},
  grid style={line width=.2pt,draw=gray!20},
  axis background/.style={fill=black!6,fill opacity=0.85}]
\addplot[fso N1]  table[x=eta,y=r1]{gainbenefit_gg_inset.dat};
\addplot[fso N5]  table[x=eta,y=r5]{gainbenefit_gg_inset.dat};
\addplot[fso N20] table[x=eta,y=r20]{gainbenefit_gg_inset.dat};
\end{axis}
\end{tikzpicture}\caption{Relative benefit of $\protect\widehat{M}$ over the unamplified $M{=}1$ receiver\new{,
$\bar{\mathcal{G}}(\protect\widehat{M})/\bar{\mathcal{G}}(1)$,} against normalised
thermal noise, for $N\in\{1,5,20\}$. Gamma--gamma\new{, extreme turbulence},
$\alpha{=}\beta{=}0.4317$ ($\sigma_{I}^{2}{=}10$), $k_{A}{=}0.7$, $K_{b}{=}%
50$, $\sigma_{\mathrm{th}}^{2}{=}10^{4}$, $\bar n$ from $3$ to $300$. Curves
from \eqref{eq:mgf_reg}; circles independent Monte Carlo. \new{Inset: $0.1\le\eta_{\mathrm{th}}\le10$ with an enlarged vertical axis (dotted box).}}%
\label{fig:gainratio}%
\end{figure}
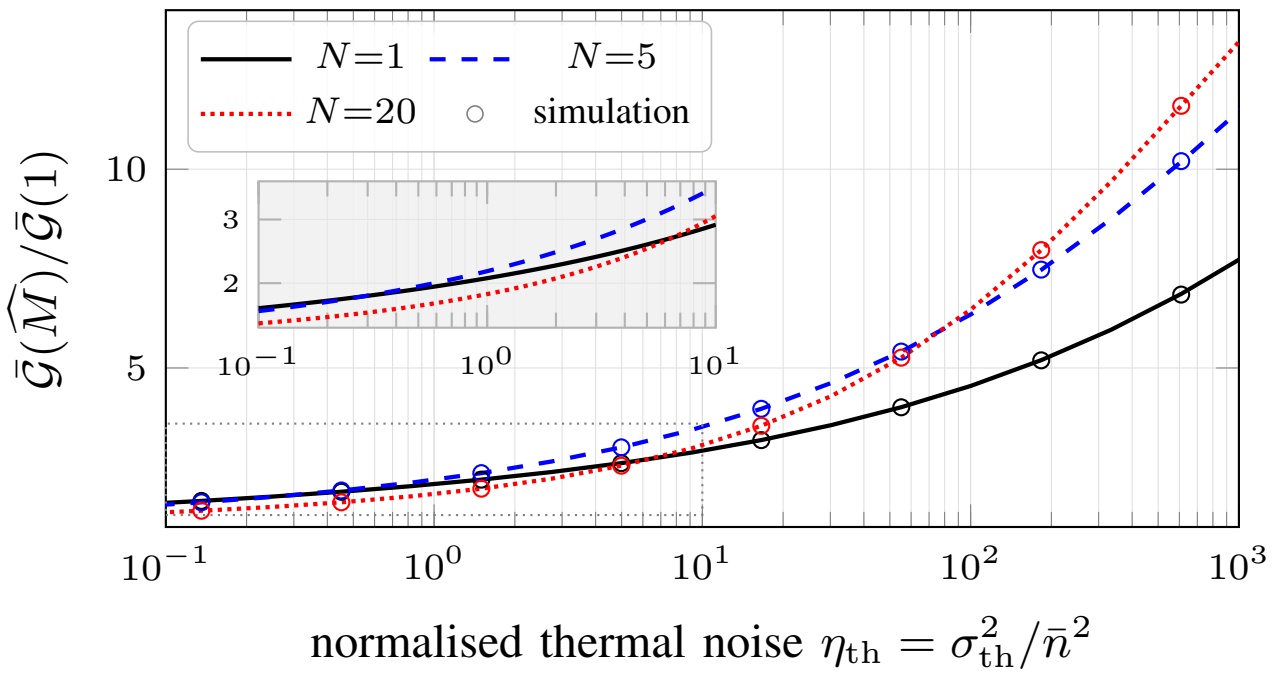

Fig.~\ref{fig:gainratio} asks separately what optimising the gain is worth, \new{in extreme turbulence ($\sigma_{I}^{2}=10$)}. It plots the relative benefit of $\widehat{M}$ over the unamplified $M=1$ receiver\new{,
the ratio $\bar{\mathcal{G}}(\widehat{M})/\bar{\mathcal{G}}(1)$,} against the normalised thermal noise $\eta
_{\mathrm{th}}=\sigma_{\mathrm{th}}^{2}/\bar n^{2}$, for three diversity
orders. The benefit grows monotonically with $\eta_{\mathrm{th}}$, exceeding
an order of magnitude \new{for $N\ge5$}. So avalanche gain helps most, in \emph{relative} terms, where thermal noise limits the link, although the envelope itself \new{is small there (Fig.~\ref{fig:mopt} at low $\bar n$)}. The effect of diversity changes sign
along the sweep \new{(inset)}. At small $\eta_{\mathrm{th}}$ the arrays have a lower ratio than $N=1$ ($N=20$ up to $\eta_{\mathrm{th}}\approx6$, $N=5$ only below about $0.3$): with $\mathbb{E}[H]=N$ an array collects more light, so its link is less floor-limited and avalanche gain has less to add. At large $\eta_{\mathrm{th}}$ the ordering
reverses: deep in the floor-limited corner both receivers are linear in
$\gamma$, so \new{as $\eta_{\mathrm{th}}\to\infty$, beyond the plotted range,} the ratio tends to the noise-floor ratio $c(1)/c(\widehat{M}%
)\approx21.7$, which does not depend on $N$. $N$ sets only how fast the ratio approaches this limit; here the larger arrays are closer to it.

\begin{figure}[t]
\centering
\ifmarkup\color{blue}\fi
\begin{tikzpicture}
\begin{semilogxaxis}[fso,width=0.98\columnwidth,height=5cm,
  xlabel={mean signal count $\bar n$},ylabel={$\bar{\mathcal{G}}/\ln 2$ (bits)},
  title={(a) against $\bar n$, $M{=}20$},
  xmin=1,xmax=1000,ymin=0,ymax=6,
  legend style={at={(0.02,0.98)},anchor=north west}]
\addplot[thick,black]                table[x=nbar,y=egc4]  {mrc_fig.dat} node[pos=0.8,below,sloped,font=\scriptsize] {$N{=}4$};
\addplot[thick,black,dashed]         table[x=nbar,y=up4]   {mrc_fig.dat};
\addplot[thick,red,forget plot]      table[x=nbar,y=egc20] {mrc_fig.dat};
\addplot[thick,red,dashed,forget plot] table[x=nbar,y=up20] {mrc_fig.dat} node[pos=0.7,above,sloped,font=\scriptsize] {$N{=}20$};
\addplot[fso sim,black,forget plot] table[x=nbar,y=mrc4]  {mrc_fig_mc.dat};
\addplot[fso sim,red,forget plot]   table[x=nbar,y=mrc20] {mrc_fig_mc.dat};
\legend{lower edge\text{, }$\frac{aH^{2}}{bH+Nc}$,upper edge\text{, }$\frac{aH^{2}}{bH+c}$}
\end{semilogxaxis}
\end{tikzpicture}\\[2pt]
\begin{tikzpicture}
\begin{semilogxaxis}[fso,width=0.98\columnwidth,height=5cm,
  xlabel={average avalanche gain $M$},ylabel={$\bar{\mathcal{G}}/\ln 2$ (bits)},
  title={(b) against $M$, $\bar n{=}100$},
  xmin=1,xmax=100,ymin=0,ymax=5]
\addplot[thick,black]                table[x=M,y=egc4]  {mrc_vs_M.dat} node[pos=0.85,below,sloped,font=\scriptsize] {$N{=}4$};
\addplot[thick,black,dashed]         table[x=M,y=up4]   {mrc_vs_M.dat};
\addplot[thick,red]                  table[x=M,y=egc20] {mrc_vs_M.dat};
\addplot[thick,red,dashed]           table[x=M,y=up20]  {mrc_vs_M.dat} node[pos=0.85,above,sloped,font=\scriptsize] {$N{=}20$};
\addplot[fso sim,black] table[x=M,y=mrc4]  {mrc_vs_M_mc.dat};
\addplot[fso sim,red]   table[x=M,y=mrc20] {mrc_vs_M_mc.dat};
\end{semilogxaxis}
\end{tikzpicture}
\caption{Ergodic envelope of MRC and its bracket \eqref{eq:mrc_bracket}, for
$N$ i.i.d.\ gamma--gamma $(4,2.5)$ apertures, default receiver: (a) against
$\bar n$, $M{=}20$; (b) against $M$, $\bar n{=}100$. Lines: the two edges by
Lemma~\ref{lem:mgf}; circles: MRC, Monte Carlo ($10^{6}$ fades).}%
\label{fig:mrc}%
\end{figure}
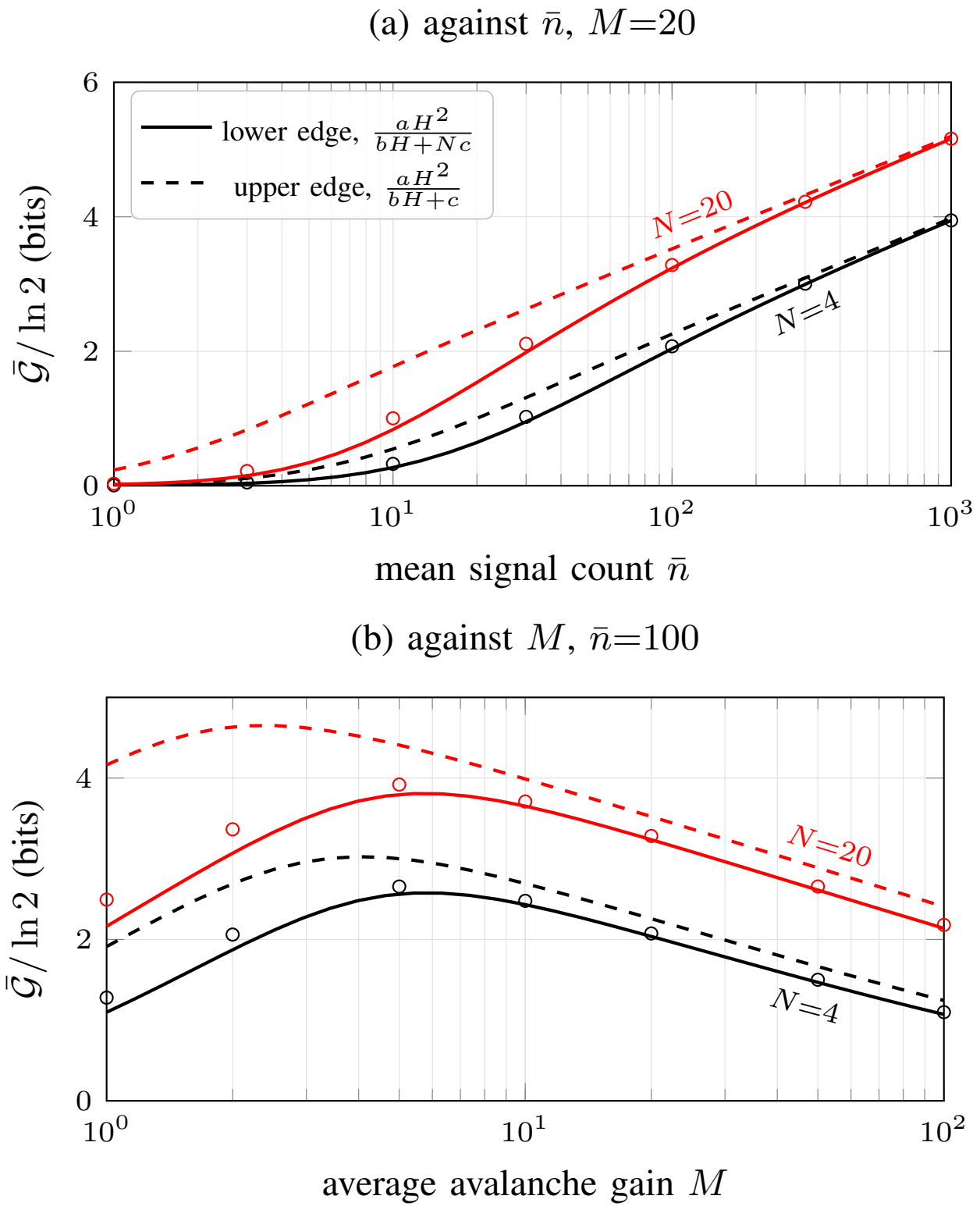

\subsection{Correlated apertures}

\label{sec:corrres} 
\begin{figure}[t]
\centering
\begin{minipage}{0.49\textwidth}\centering
\begin{tikzpicture}
\begin{semilogxaxis}[fso,width=0.96\linewidth,height=5cm,
  xlabel={mean signal count $\bar n$},
  ylabel={$\bar{\mathcal{G}}(\varrho)/\bar{\mathcal{G}}(0)$},
  title={(a) correlation effect versus count},
  legend style={at={(0.98,0.98)},anchor=north east},
  xmin=5,xmax=1000,ymin=0.9,ymax=1.12,
  ]
\addplot[thick,blue] table[x=nbar,y=r03]{corr_ratio_nbar.dat};
\addplot[thick,red,dashed] table[x=nbar,y=r06]{corr_ratio_nbar.dat};
\addplot[thick,black!40!green,densely dotted] table[x=nbar,y=r09]{corr_ratio_nbar.dat};
\addplot[thin,black,densely dotted,forget plot] coordinates {(5,1)(2000,1)};
\addplot[fso sim,blue,forget plot]           table[x=nbar,y=r03]{corr_nbar_mc2.dat};
\addplot[fso sim,red,forget plot]            table[x=nbar,y=r06]{corr_nbar_mc2.dat};
\addplot[fso sim,black!40!green,forget plot] table[x=nbar,y=r09]{corr_nbar_mc2.dat};
\addlegendimage{fso sim,black}
\legend{$\varrho=0.3$,$\varrho=0.6$,$\varrho=0.9$,simulation}
\end{semilogxaxis}
\end{tikzpicture}\end{minipage}\hfill
\begin{minipage}{0.49\textwidth}\centering
\begin{tikzpicture}
\begin{axis}[fso,width=0.96\linewidth,height=5cm,
  xlabel={correlation coefficient $\varrho$},
  ylabel={$\bar{\mathcal{G}}(\varrho)/\bar{\mathcal{G}}(0)$},
  title={(b) versus correlation, gain $\widehat M$},
  legend style={at={(0.02,0.03)},anchor=south west},
  xmin=0,xmax=1,ymin=0.92,ymax=1.005,
  ]
\addplot[thick,blue,forget plot]                  table[x=rho,y=equiD]{corr_gg_rho.dat};
\addplot[thick,black!40!green,forget plot]        table[x=rho,y=equiS]{corr_gg_rho.dat} node[pos=0.75,below,sloped,font=\scriptsize] {$\sigma_I^2{=}1.59$};
\addplot[thick,blue,dashed,forget plot]           table[x=rho,y=expD]{corr_gg_rho.dat} node[pos=0.755,above,sloped,font=\scriptsize] {$\sigma_I^2{=}0.75$};
\addplot[thick,black!40!green,dashed,forget plot] table[x=rho,y=expS]{corr_gg_rho.dat};
\addplot[fso sim,blue,forget plot]           table[x=rho,y=equiD]{corr_gg_rho_mc.dat};
\addplot[fso sim,blue,forget plot]           table[x=rho,y=expD]{corr_gg_rho_mc.dat};
\addplot[fso sim,black!40!green,forget plot] table[x=rho,y=equiS]{corr_gg_rho_mc.dat};
\addplot[fso sim,black!40!green,forget plot] table[x=rho,y=expS]{corr_gg_rho_mc.dat};
\addlegendimage{thick,black}\addlegendentry{equal correlation}
\addlegendimage{thick,black,dashed}\addlegendentry{exponential decay}
\addlegendimage{fso sim,black}\addlegendentry{simulation}
\end{axis}
\end{tikzpicture}\end{minipage}
\caption{Aperture correlation\new{:} (a) \new{equicorrelated log-normal branches, by} the transform \eqref{eq:corrmgf_equi}\new{,} versus mean
count ($N{=}4$, $\sigma_{I}^{2}{=}0.5$, $M{=}20$); (b) \new{gamma--gamma branches,} versus $\varrho$ at
$\bar{n}{=}100$ with $\protect\widehat{M}$, $N{=}\new{4}$\new{, $(\alpha,\beta)=(4,2.5)$ and $(2.06,1.34)$; solid: equal correlation
\eqref{eq:corrgg}, dashed: exponential decay~\cite{Zhang2018corr}. Markers: Monte Carlo.}}%
\label{fig:corr}%
\end{figure}
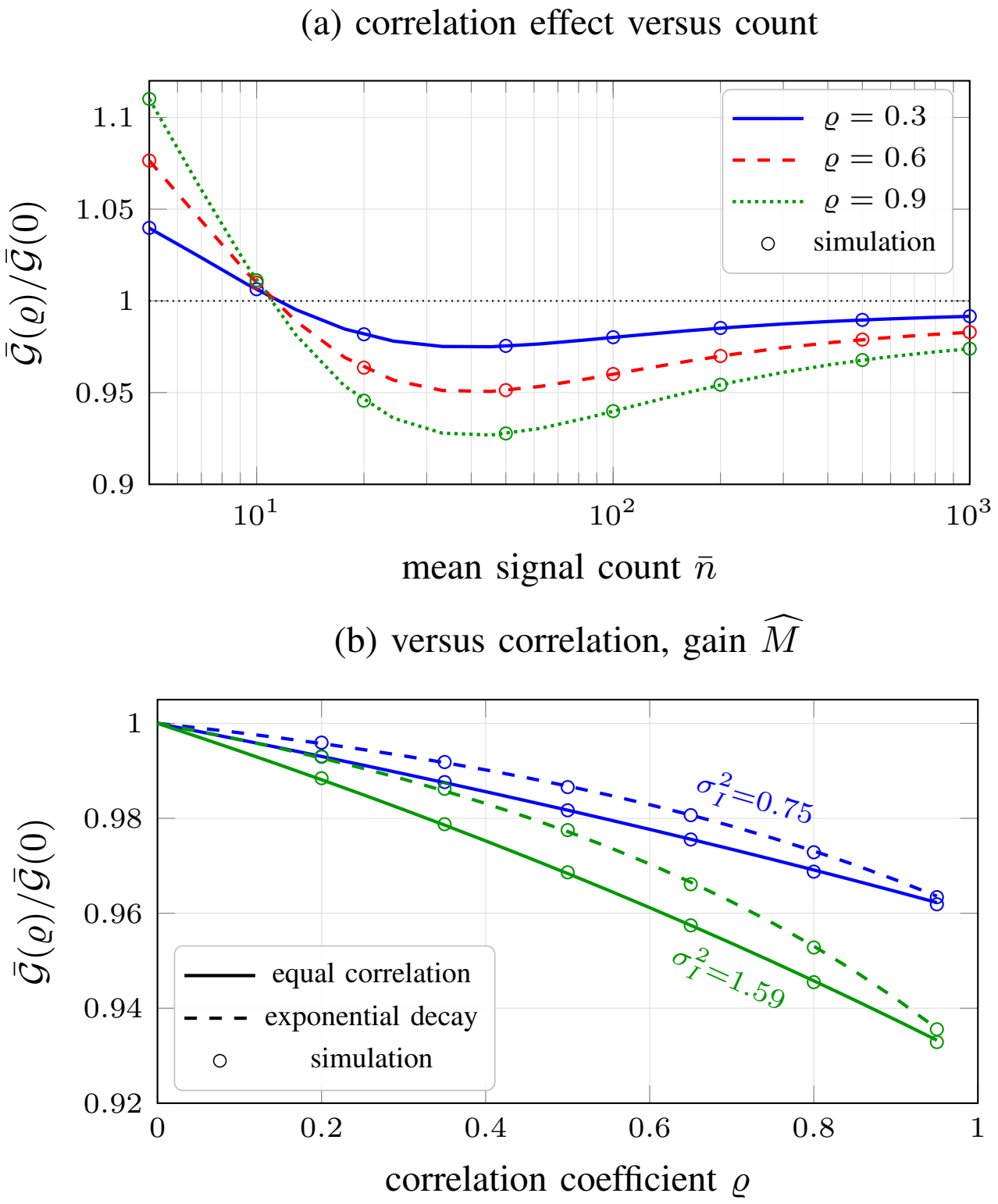

\new{We now evaluate the transforms of Section~\ref{sec:corr}.} Fig.~\ref{fig:corr} shows the ratio $\bar{\mathcal{G}}(\varrho)/\bar{\mathcal{G}}(0)$, because the envelope curves themselves are too close to tell apart.

The order of the curves changes with $\bar n$, as the four corners predict: a shared fade keeps $\mathbb{E}[H]$ but increases $\mathrm{Var}(H)$, and so $\mathbb{E}[H^{2}]$. Below $\bar n\approx10$ the
floor-limited corner, whose leading term is proportional to $\mathbb{E}%
[H^{2}]$, rewards that inflation and correlation is mildly beneficial. Above
it the \new{high-SNR} corner penalises the widened spread of $\ln H$, and the
penalty grows with $\varrho$ \new{(Fig.~\ref{fig:corr}(a)), consistent with the outage results
of~\cite{Zhu2018corr}, and} with turbulence strength \new{(Fig.~\ref{fig:corr}(b))}. We never need the joint \new{density} of the branches or the density of their sum.

\begin{newpart}
Fig.~\ref{fig:corr}(b) tests a second correlation pattern on the gamma--gamma
model. We plot $\bar{\mathcal{G}}(\varrho)/\bar{\mathcal{G}}(0)$ against
$\varrho$ for $N=4$ apertures and two turbulence strengths, with equal
correlation by \eqref{eq:corrgg} (solid) and with exponential decay by the
series of~\cite{Zhang2018corr} (dashed); for exponential decay, $\varrho$ is
the correlation of adjacent apertures. We observe that the loss grows with
$\varrho$ and with turbulence strength under both patterns, and that it is
smaller under exponential decay; the gap between the two patterns is largest
at moderate $\varrho$ and closes at both ends. The reason is the spread of
$H$. For this model $\mathrm{Cov}(h_{i},h_{j})=\mathrm{Corr}(W_{i},W_{j})
/\alpha$, so $\mathrm{Var}(H)=\sum_{i,j}\mathrm{Cov}(h_{i},h_{j})$ is smaller
under exponential decay for every $0<\varrho<1$, since $\varrho^{|i-j|}<\varrho$
for $|i-j|\ge2$, and the two patterns coincide at $\varrho=0$ and
$\varrho=1$. Since $\varrho=e^{-d/d_{c}}$, the horizontal axis can also be read as the aperture spacing.
\end{newpart}

\begin{newpart}
\subsection{A visible light link with an angle-diversity receiver}

\label{sec:peakres}

In indoor visible light communication (VLC), not every LED that lights a
room sends data at a given time~\cite{YinHaas2018cov}, and the active LEDs
can send the same signal to a user (joint transmission)~\cite{YinHaas2019jt}.
We use these two models. The $N_{\mathrm{L}}$ LEDs form a square grid at
height $L$. Each LED is active with probability $p$; idle LEDs \new{send no data, and we neglect the shot noise of their
light. All} active LEDs send the same signal. The user has an
angle-diversity receiver (ADR)~\cite{AlSakkaf2024adr,Zeng2025adr} with $N$
detectors. Detector $i$ is tilted by $\theta$ from the vertical and faces the
azimuth $\omega_{i}=2\pi i/N$. Each detector has the field of view $\Psi$ and
its own APD and amplifier, and the outputs are added. Eye safety sets a peak
limit and dimming sets the average~\cite{Xu2017,Fu2021}, so we use the input
of Corollary~\ref{cor:peak}. Let the user be at horizontal distance $r_{\ell}$
and azimuth $\alpha_{\ell}$ from the axis of LED $\ell$. The gain from LED
$\ell$ to detector $i$ is then~\cite[Eq.~(4)]{Fu2021}
\begin{equation}
\begin{aligned}
h_{\ell i}&=\frac{C}{d_{\ell}^{2}}\Bigl(\frac{L}{d_{\ell}}\Bigr)^{m}\cos\psi_{\ell i}\;
\mathbf{1}\{\psi_{\ell i}\le\Psi\},\\
\cos\psi_{\ell i}&=\bigl(L\cos\theta-r_{\ell}\sin\theta\cos(\alpha_{\ell}-\omega_{i})\bigr)/d_{\ell},
\end{aligned}
\label{eq:lambgain}%
\end{equation}
with $d_{\ell}^{2}=r_{\ell}^{2}+L^{2}$, $m$ the Lambertian order and $C$ the
constant of~\cite{Fu2021}. With $B_{\ell}\in\{0,1\}$ the activity of LED
$\ell$, the combined gain is $H=\sum_{\ell}B_{\ell}H_{\ell}$, where
$H_{\ell}=\sum_{i}h_{\ell i}$ is fixed by the user position. Hence
\begin{equation}
\mathcal{M}_{H}(z)=G_{B}\bigl(e^{-zH_{1}},\dots,e^{-zH_{N_{\mathrm{L}}}}\bigr),
\label{eq:adrmgf}%
\end{equation}
with $G_{B}(s)=\mathbb{E}[\prod_{\ell}s_{\ell}^{B_{\ell}}]$ the joint PGF of the
activity, and $\bar{\mathcal{G}}_{X}$ is \eqref{eq:mgf_reg} with
\eqref{eq:adrmgf}. We compare independent activity and one LED active at a time,
\begin{equation}
G_{B}(s)=\prod_{\ell}(1-p+ps_{\ell}),\qquad G_{B}(s)=\frac{1}{N_{\mathrm{L}}}\sum_{\ell}s_{\ell},
\label{eq:pgflaws}%
\end{equation}
and only the LED at the centre of the room active. For independent activity,
\eqref{eq:adrmgf} has $N_{\mathrm{L}}$ factors, while direct averaging needs
$2^{N_{\mathrm{L}}}$ activity patterns; any other activity law enters only
through $G_{B}$. When no active LED is in view, $H=0$. This case needs no special step: by \eqref{eq:root_relations}, it adds zero to \eqref{eq:mgf_reg}. Then $\mathbb{E}[\ln H]=-\infty$, so only $\bar{\mathcal{G}}_{X}-D_{X}$ bounds $\mathbb{E}[I(H)]$ from below. For joint transmission, Yin and Haas~\cite{YinHaas2019jt} approximate the
received signal by moment matching to find the SINR coverage of one upward
detector; \eqref{eq:adrmgf} gives the exact envelope of an ADR with
signal-dependent noise.

\begin{figure}[t]
\centering
\begin{tikzpicture}
\begin{axis}[fso,name=main,
xmode=log,
width=0.98\columnwidth,height=5cm,
  xlabel={mean signal count $\bar n$},
  ylabel={$\bar{\mathcal{G}}_{X}/\ln 2$ (bits)},
    legend style={at={(0.02,0.98)},anchor=north west,legend columns=2},
xmin=10, xmax=1e4,
  ymin=0,ymax=4.9]
\addplot[fso N5]  table[x=nbar,y=corner_ind] {vlc_act3.dat};
\addplot[fso N20] table[x=nbar,y=corner_one] {vlc_act3.dat};
\addplot[fso N1]  table[x=nbar,y=corner_fix] {vlc_act3.dat};
\addplot[fso sim,blue,forget plot] table[x=nbar,y=corner_ind] {vlc_act3_abs_mc.dat};
\addplot[fso sim,red,forget plot]  table[x=nbar,y=corner_one] {vlc_act3_abs_mc.dat};
\addlegendimage{fso sim,black}
\legend{independent,one active,centre LED only,simulation}
\addplot[fso ref,gray,forget plot] coordinates {(200,0.35) (800,0.35) (800,1.75) (200,1.75) (200,0.35)};
\coordinate (insetpos) at (rel axis cs:0.03,0.26);
\end{axis}
\begin{axis}[fso,xmode=log,
  at={(insetpos)},anchor=outer south west,
  width=0.52\columnwidth,height=2.55cm,
  xmin=200,xmax=800,ymin=0.35,ymax=1.75,
  xtick={200,400,800},xticklabels={200,400,800},
  ytick={0.5,1,1.5},
  tick label style={font=\tiny},
  axis line style={draw=black!30},
  every tick/.style={black!30},
  grid style={line width=.2pt,draw=gray!20},
  axis background/.style={fill=black!6,fill opacity=0.85}]
\addplot[fso N5]  table[x=nbar,y=ind] {vlc_corner_inset.dat};
\addplot[fso N20] table[x=nbar,y=one] {vlc_corner_inset.dat};
\addplot[fso N1]  table[x=nbar,y=fix] {vlc_corner_inset.dat};
\end{axis}
\end{tikzpicture}
\caption{Envelope of an ADR user $0.3$~m from the walls in a corner of a
$5\times5$~m room under a $5\times5$ LED grid ($1$~m apart, $p=1/25$, one
active LED on average), for three activity laws. $N=5$, $\theta=30^{\circ}$,
$\Psi=50^{\circ}$, $L=2.15$~m, $m=1$; APD at $\widehat M$ of \eqref{eq:Mhat} at the mean count per detector, default receiver, $A=3$; $\bar n$: mean count of an upward-facing detector directly below one LED. Lines: \eqref{eq:mgf_reg}
with \eqref{eq:adrmgf} and $a$ replaced by $av$; markers: Monte Carlo (the
centre-LED curve has no randomness). Inset: $200\le\bar n\le800$
(dotted box).}%
\label{fig:vlc}%
\end{figure}
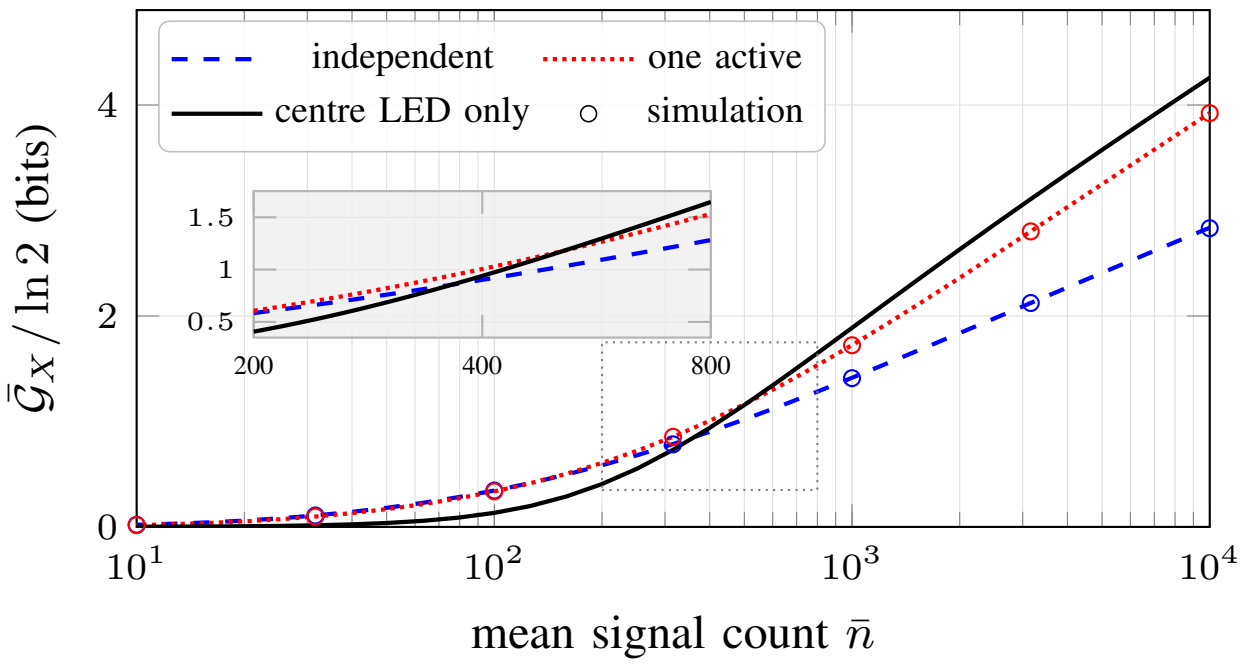
Fig.~\ref{fig:vlc} shows that the best activity law depends on the signal
level. At low $\bar n$, both random laws are above the centre LED. By the
floor corner of \eqref{eq:fourcorners}, the envelope there follows
$\mathbb{E}[H^{2}]$, which the LEDs near the user dominate; as $\bar n\to0$,
the ratio of independent activity to the centre LED tends to the ratio of
$\mathbb{E}[H^{2}]$, $16.6$. At high $\bar n$ the order reverses, for two
reasons. First, with independent activity no LED is active with probability
$P_{0}=0.36$, and then $H=0$, so the slope of the envelope against $\ln\bar n$ is multiplied by $1-P_{0}$: from $\bar n=10^{3}$ to $10^{4}$ the curve rises $0.65$ times as much as with one LED active. Second,
with one LED active at a time, $H>0$, but at high SNR the envelope follows
$\mathbb{E}[\ln H]$ (Proposition~\ref{prop:corners}), and most LEDs are far
from the corner: the geometric mean of their gains ($0.24$) is below the gain
of the centre LED ($0.29$), although their arithmetic mean is twice as large.
So spreading the activity over many LEDs raises $\mathbb{E}[H^{2}]$ but
lowers $\mathbb{E}[\ln H]$, as correlated fading does in
Fig.~\ref{fig:corr}.
\end{newpart}

\section{Conclusion}

\label{sec:conclusion} This paper developed an exact gain-MGF framework for
the ergodic analysis of aperture-diversity APD-based FSO links. A three-root
factorisation converts the logarithmic average of the rational SNR into a
single integral that requires neither the SNR distribution nor the density of
the combined gain. The framework handles non-identical \new{and correlated} apertures
whenever the aggregate-gain transform is
available. Under
signal-dependent noise, we derived two-sided mutual-information
bounds \new{for a general intensity input} and a second
lower bound\new{,} tighter at high SNR. In the envelope, shot noise changes the fading statistic from $\mathbb{E}[H^{2}]$ to $\mathbb{E}[H]$ at low SNR and halves the coefficient of $\mathbb{E}[\ln H]$ at high SNR. \new{For MRC, we proved bounds that meet when shot noise
dominates. Our numerical results show that} the
cube-root rule \eqref{eq:Mhat} \new{loses little of the envelope against} per-fade gain adaptation\new{, except in extreme turbulence, and that, in the example of Fig.~\ref{fig:apertures} with the best avalanche gain, small detectors at their own bandwidths outperform one large detector of the same area. These results assume the conditional Gaussian
APD model, perfect receiver CSI and independent branch noises.}

\appendices

\section{Proof of Theorem~\ref{thm:sandwich}}

\label{app:thm1} We prove the two edges of \eqref{eq:sandwich} separately.
Both hold for any $b\ge0$, and neither assumes $W$ independent of $X$.

As $Y$ depends on the input only through $S$, the chain $X\!\to\!S\!\to\!Y$ is
Markov, so $I(X;Y\mid H)=I(S;Y\mid H)$; we adopt \eqref{eq:sdg3} as the
channel model, and the bounds below hold exactly for it. We therefore treat
$S$ as the channel input throughout, in \emph{nats}.

\emph{Lower edge (linear-MMSE / worst-case noise).} Write $I=h(S)-h(S\mid Y)$.
Max-entropy at fixed variance bounds the posterior entropy by its Gaussian
value, and the minimum MSE is at most the linear MSE, so with $\ell
(H)\triangleq\lmmse(S\mid Y)$,
\begin{equation}
h(S\mid Y)\;\le\;\tfrac12\ln\!\bigl(2\pi e\,\mmse(S\mid Y)\bigr) \;\le
\;\tfrac12\ln\!\bigl(2\pi e\,\ell(H)\bigr). \label{eq:hSY}%
\end{equation}
Since $\mathbb{E}[W\mid S]=0$, the scalar LMMSE error is $\ell(H)=\mathrm{Var}%
(S)\,\mathrm{Var}(W)/(\mathrm{Var}(S)+\mathrm{Var}(W))$ with $\mathrm{Var}%
(W)=\mathbb{E}[\mathrm{Var}(W\mid X)]=bH+Nc$ \new{and $\mathrm{Var}(S)=avH^{2}$},
whence, by \new{\eqref{eq:geff3}},
\begin{equation}
\frac{\mathrm{Var}(S)}{\ell(H)}=1+\frac{\mathrm{Var}(S)}{bH+Nc}=1+\new{v}\gamma(H).
\label{eq:varratio}%
\end{equation}
The input entropy is $h(S)=\tfrac12\ln(2\pi e\,\mathrm{Var}(S))-\new{D_{X}}$, where
$\new{D_{X}}=\mathrm{D}_{\mathrm{KL}}(p_{S}\Vert\phi)$ is the gap to the
variance-matched Gaussian. Combining with
\eqref{eq:hSY}--\eqref{eq:varratio},
\begin{align}
I(H)  &  =h(S)-h(S\mid Y) \;\ge\;\tfrac12\ln\frac{\mathrm{Var}(S)}{\ell
(H)}-\new{D_{X}}\nonumber\\
&  =\tfrac12\ln(1+\new{v}\gamma(H))-\new{D_{X}} \;=\;\new{\mathcal{G}_{X}(H)-D_{X}}, \label{eq:lower}%
\end{align}
clipped at $0$ where \new{$\mathcal{G}_{X}<D_{X}$}. This is an estimation-theoretic bound
\cite{CoverThomas} needing no mismatched decoder, and -- crucially -- it
invokes \emph{no} independence between $W$ and $X$, so it holds verbatim for
the signal-dependent noise of \eqref{eq:sdg3}. By affine invariance of
relative entropy \new{$D_{X}$}$=\mathrm{D}_{\mathrm{KL}}(p_{X}\Vert\phi)$; for
$X\sim\mathrm{Exp}$ \new{(Corollary~\ref{cor:exp})}, $h(X)=1$ and $\tfrac12\ln(2\pi e\,\mathrm{Var}
X)=\tfrac12\ln(2\pi e)$ give $D=\tfrac12\ln(2\pi/e)$, independent of the mean.

\emph{Upper edge (max-entropy converse).} Now $I=h(Y)-h(Y\mid X)$. Given $X$,
\eqref{eq:sdg3} is Gaussian with variance $bHX+Nc$, so $h(Y\mid X)=\tfrac
12\mathbb{E}\ln[2\pi e(bHX+Nc)]$; and $h(Y)\le\tfrac12\ln[2\pi e\,\mathrm{Var}%
(Y)]$ with $\mathrm{Var}(Y)=a\new{v}H^{2}+bH+Nc$. Subtracting and cancelling $2\pi
e$,
\begin{align}
I(H)  &  \le\tfrac12\ln\!\bigl(a\new{v}H^{2}+bH+Nc\bigr)-\tfrac12\mathbb{E}%
\ln\!\bigl(bHX+Nc\bigr)\nonumber\\
&  =\underbrace{\tfrac12\ln\frac{a\new{v}H^{2}+bH+Nc}{bH+Nc}}_{=\,\new{\mathcal{G}_{X}}%
(H)}\nonumber\\
&  \quad+\underbrace{\tfrac12\!\left[  \ln(bH+Nc)-\mathbb{E}\ln
(bHX+Nc)\right]  } _{=\,\new{J_{X}}(H)}. \label{eq:upper}%
\end{align}
\new{$J_{X}\ge0$} is Jensen's inequality for the concave $\ln$ (using $\mathbb{E}%
[bHX+Nc]=bH+Nc$), with equality for $H>0$ \new{if and only if} $b=0$ \new{(for $v>0$)}. For the unit-mean
exponential $X$, as $H$ grows
past the crossover gain ($H\gg Nc/b$, shot-noise-limited), $\mathbb{E}%
\ln(bHX+Nc)\!\to\!\ln(bH)+\psi(1)$, where $\psi$ is the digamma function and
$\psi(1)=-\gamma_{\mathrm{E}}$, giving $J\!\to\!\gamma_{\mathrm{E}}/2$.
\new{For a general input with $\mathbb{E}[\ln X]>-\infty$ (so
$\mathbb{E}|\ln X|<\infty$, as $(\ln X)^{+}\le X$), dominated convergence, with $|\ln((bHX+Nc)/(bH+Nc))|\le|\ln X|$, gives
$J_{X}\to-\frac12\mathbb{E}[\ln X]$ in the same limit,
which with \eqref{eq:lower} gives the width in
Theorem~\ref{thm:sandwich}.}
\hfill$\blacksquare$

\noindent\emph{Acknowledgment:} \new{The authors used Claude (Anthropic) for assistance with language editing, LaTeX, Python code and checks of derivations, and take full responsibility for this work.} 
\balance
\bibliographystyle{IEEEtran}
\bibliography{IEEEabrv,references}

\end{document}